\documentclass[longauth]{aa}
\usepackage[colorlinks=true, allcolors=blue]{hyperref}

\usepackage[utf8]{inputenc}
\usepackage{xcolor}
\usepackage{graphicx}
\usepackage[varg]{txfonts}
\usepackage{afterpage}
\usepackage{CJK}
\usepackage{placeins}
\usepackage{longtable}
\usepackage{amsmath} 
\usepackage{footnote}
\usepackage{rotating}
\usepackage{booktabs}
\usepackage{siunitx}
\usepackage{graphicx}
\usepackage{float} 
\usepackage{fancyhdr}
\usepackage{threeparttable}
\usepackage{enumitem}
\usepackage{multirow}
\usepackage{orcidlink}
\usepackage{ulem}
 
\begin{document}
\nolinenumbers
\let\linenumbers\relax

    \title{SN 2025gvs: A short-plateau Type IIP supernova from a low-mass red supergiant progenitor}

   \subtitle{}
\author{
    Ze-Hui~Peng\orcidlink{0009-0000-7773-553X}\inst{\ref{inst1}} 
    \and Ning-Chen~Sun\orcidlink{0000-0002-4731-9698}\inst{\ref{UCAS}, \ref{NAOC}, \ref{inst3}}\thanks{Corresponding authors : sunnc@ucas.ac.cn (SNC)}
    \and Qiang~Xi\orcidlink{0009-0004-0154-1295}\inst{\ref{UCAS},\ref{NAOC}}
    \and Jiewei~Zhao\orcidlink{0009-0009-8633-8582}\inst{\ref{inst5}, \ref{inst8}} 
    \and Brajesh Kumar\orcidlink{0000-0001-7225-2475}\inst{\ref{inst5}, \ref{inst8}}
    \and Zi-Yang~Wang\orcidlink{0000-0002-0025-0179} \inst{\ref{UCAS},\ref{NAOC}} 
    \and David~Aguado\orcidlink{0000-0001-5200-3973}\inst{\ref{inst12},\ref{inst13}}
    \and Fr{\'e}d{\'e}rick Poidevin\orcidlink{0000-0002-5391-5568}\inst{\ref{inst12},\ref{inst13}}
    \and Ismael~P\'erez-Fournon\orcidlink{0000-0002-2807-6459}\inst{\ref{inst12},\ref{inst13}}
    \and Yiming~Mao\orcidlink{0000-0003-3184-7733}\inst{\ref{NAOC}, \ref{inst2}}
    \and Kanthanakorn~Noysena\orcidlink{0000-0001-9109-8311}\inst{\ref{inst11}}
    \and Chun~Chen\orcidlink{0009-0004-4767-3146}\inst{\ref{inst9}, \ref{inst10}}
    \and Xiaohan~Chen\orcidlink{0009-0007-2538-5102}\inst{\ref{UCAS},\ref{NAOC}}
    \and Xinyue~Li\orcidlink{0009-0006-8493-2930}\inst{\ref{UCAS}}
    \and C\'esar Rojas-Bravo\orcidlink{0000-0002-7559-315X}\inst{\ref{UCAS},\ref{NAOC}}
    \and Samaporn~Tinyanont\orcidlink{0000-0002-1481-4676}\inst{\ref{inst11}}
    \and Krittapas~Chanchaiworawit\orcidlink{0000-0002-9650-4371}\inst{\ref{inst11}}
    \and Justyn~Maund\orcidlink{0000-0003-0733-7215}\inst{\ref{inst16}}
    \and Klaas~Wiersema\orcidlink{0000-0002-9133-7957}\inst{\ref{inst19}}
    \and Junjie~Jin\orcidlink{0000-0002-8402-3722}\inst{\ref{NAOC}}
    \and Beichuan~Wang\orcidlink{0009-0001-5324-2631} \inst{\ref{UCAS},\ref{NAOC}}
    \and Yu~Zhang\orcidlink{0000-0003-2536-2641}\inst{\ref{NAOC}}
    \and Min~He\orcidlink{0000-0001-6139-7660}\inst{\ref{NAOC}}
    \and Haiyang~Mu\orcidlink{0009-0005-0716-0247}\inst{\ref{NAOC}}
    \and Rui~Wang\orcidlink{0009-0000-9362-3642}\inst{\ref{NAOC}}
    \and Jie~Zheng\orcidlink{0000-0001-6637-6973}\inst{\ref{NAOC}}
    \and Ping~Chen\orcidlink{0000-0003-0853-6427}\inst{\ref{inst14},\ref{inst15}}
    \and Zhen~Guo\orcidlink{0000-0003-0292-4832}\inst{\ref{inst6},\ref{inst7}}
    \and Wenxiong~Li\orcidlink{0000-0002-0096-3523}\inst{\ref{NAOC}}
    \and David~L\'opez Fern\'andez-Nespral\orcidlink{0000-0002-5402-0002}\inst{\ref{inst12},\ref{inst13}}
    \and Alicia~L\'opez Oramas\orcidlink{0000-0003-4603-1884}\inst{\ref{inst12},\ref{inst13}}
    \and Zexi~Niu\orcidlink{0000-0002-3651-0681}\inst{\ref{NAOC},\ref{UCAS}}
    \and Anyu~Wang\orcidlink{0009-0008-0187-0020}\inst{\ref{UCAS}, \ref{NAOC}}
    \and Yanan~Wang\orcidlink{0000-0003-3207-5237}\inst{\ref{NAOC}}
    \and Junqing Xia\orcidlink{0000-0003-4621-754X}\inst{\ref{inst1}, \ref{inst3}}
    \and Hong~Wu\orcidlink{0000-0002-4333-3994}\inst{\ref{NAOC},\ref{UCAS}}
    \and Jifeng~Liu\orcidlink{0000-0002-2874-2706}\inst{\ref{NAOC},\ref{UCAS},\ref{inst3}}
}
\institute{
\label{inst1}School of Physics and Astronomy, Beijing Normal University, Beijing 100875, P.R. China \and
\label{UCAS}School of Astronomy and Space Science, University of Chinese Academy of Sciences, Beijing 100049,  P.R. China \and
\label{NAOC}National Astronomical Observatories, Chinese Academy of Sciences, Beijing 100101, P.R. China \and
\label{inst3}Institute for Frontiers in Astronomy and Astrophysics, Beijing Normal University, Beijing 100101, P.R. China \and
\label{inst5}South-Western Institute for Astronomy Research, Yunnan University, Kunming, Yunnan 650500, P.R. China \and
\label{inst8}Yunnan Key Laboratory of Survey Science, Yunnan University, Kunming, Yunnan 650500, P.R. China \and
\label{inst12}Instituto de Astrof{\'i}sica de Canarias, V{\'i}a L{\'a}ctea, 38205 La Laguna, Tenerife, Spain \and
\label{inst13}Universidad de La Laguna, Departamento de Astrof{\'i}sica, 38206 La Laguna, Tenerife, Spain \and
\label{inst2}University of Chinese Academy of Sciences, 19A Yuquan Rd, Shijingshan District, Beijing 100049, P.R. China \and
\label{inst11}National Astronomical Research Institute of Thailand (Public Organization), Chiang Mai, Thailand \and
\label{inst9}School of Physics and Astronomy, Sun Yat-sen University, Zhuhai 519082, P.R. China \and
\label{inst10}SST Science Center for the Guangdong-Hong Kong-Macau Greater Bay Area, Sun Yat-sen University, Zhuhai 519082, P.R.  China \and
\label{inst16}Department of Physics, Royal Holloway, University of London, Egham TW20 0EX, United Kingdom \and
\label{inst19}Centre for Astrophysics Research, University of Hertfordshire, Hatfield AL10 9AB, UK \and
\label{inst14}Institute for Advanced Study in Physics, Zhejiang University, Hangzhou 310058, P.R.  China  \and
\label{inst15}Institute for Astronomy, School of Physics, Zhejiang University, Hangzhou 310058, P.R.  China  \and
\label{inst6}Instituto de F{\'i}sica y Astronom{\'i}a, Universidad de Valpara{\'i}so, ave. Gran Breta{\~n}a, 1111, Casilla 5030, Valpara{\'i}so, Chile \and
\label{inst7}Chinese Academy of Sciences South America Center for Astronomy (CASSACA), National Astronomical Observatories, CAS, Beijing 100101, P.R. China 
}

   \authorrunning{Peng Z.-H., et al.} 
   \titlerunning{SN 2025gvs}
   
   \date{Received 2026; accepted 2026}
 
  \abstract
  {We present optical photometric and spectroscopic observations of the Type~IIP supernova (SN)~2025gvs. Its light curves in most red optical bands show a two-stage rise, with the $R$ band reaching a peak absolute magnitude of $M_R=-17.59$~mag about 40~d after the explosion. The $B$ band enters a plateau earlier, while the $u$ band fades rapidly, consistent with a shift of the spectral energy distribution towards longer wavelengths as the ejecta cool. 
  SN~2025gvs exhibits a plateau duration of approximately 72~d, substantially shorter than those of most Type~IIP SNe, and begins its transition towards the radioactive-decay tail earlier than typical Type~IIP SNe.
  The optical pseudo-bolometric light curve peaks at $\sim1.1\times10^{42}$~erg~s$^{-1}$, and the tail luminosity gives an estimated $^{56}$Ni mass of $0.046\pm0.010~M_\odot$. Under the adopted single-star assumptions, the Redback surrogate fit favours a red supergiant progenitor with $M_{\rm ZAMS}\simeq11~M_\odot$ and an explosion energy of $E_{\rm sn}=1.86^{+0.02}_{-0.02}\times10^{51}$~erg. 
  The semi-analytical light-curve modelling yields a similar kinetic energy of $E_{\rm k}=2.39^{+0.56}_{-0.26}\times10^{51}$~erg.
  No flash-ionisation features are detected in the earliest spectrum, and the early light-curve modelling does not require a significant contribution from interaction with circumstellar material (CSM), suggesting no clear evidence of strong ejecta--CSM interaction at early epochs. However, a broad bump is observed in the late-time light curve, which may indicate additional luminosity from ejecta--CSM interaction at larger radii.
  Although the results are consistent with a relatively low-mass progenitor from single-star evolution, a binary evolutionary pathway cannot be excluded.
  }
 
   \keywords{circumstellar matter -- supernovae: general -- supernovae:  individual:  SN 2025gvs}

   \maketitle
\section{Introduction}

Type II supernovae (SNe II) are core-collapse (CC) explosions of massive stars with initial masses $\gtrsim 8~M_{\odot}$ that retain substantial H-rich envelopes until explosion and are distinguished by prominent H Balmer lines in their spectra \citep{Filippenko1997ARA&A..35..309F}. Some more massive stars, particularly those with initial masses $\gtrsim25~M_{\odot}$, may undergo extensive mass loss and evolve into Wolf--Rayet stars, potentially producing stripped-envelope rather than Type II SNe \citep{Smartt2009MNRAS.395.1409S,Smith2014ARA&A..52..487S}. Excluding Type IIn SNe, which are characterised by prominent narrow emission lines, the remaining SNe II exhibit a continuous range of post-peak decline rates. Historically, SNe II with pronounced plateaus in their light curves have been classified as Type IIP SNe, whereas those showing more rapid and approximately linear declines in magnitude have been referred to as Type IIL SNe \citep{Levesque1979A&A....72..287B,Patat1994A&A...282..731P,Anderson2014,Valenti2016MNRAS.459.3939V}. However, observational studies suggest that these two subclasses may form a continuous sequence rather than represent distinct populations \citep{Valenti2016MNRAS.459.3939V}.

Type IIP SNe exhibit substantial luminosity diversity, with peak $V$-band absolute magnitudes spanning approximately four magnitudes, from $M_V\approx-14$ to $-18$ mag \citep{Anderson2014,Das2025PASP..137d4203D}. At the faint end, events such as SN~1997D, SN~2005cs, and SN~2024abfl are characterised by low ejecta expansion velocities, small inferred $^{56}$Ni masses, and relatively low explosion energies \citep[e.g. ][]{Turatto1998ApJ...498L.129T,Pastorello2009MNRAS.394.2266P,Chen2026arXiv260204309C}. These events provide important constraints on the relationships between progenitor properties, explosion energetics, and nucleosynthetic yields.

The characteristic plateau of Type IIP SNe is governed by hydrogen recombination and radiative diffusion within the expanding H-rich envelope. As the ejecta expands and cools, hydrogen recombines, reducing the opacity and causing the photosphere to recede inward in mass coordinates while remaining close to the recombination front. This process regulates the release of shock-deposited energy and maintains a relatively stable photospheric temperature, producing the slowly evolving optical luminosity characteristic of the plateau \citep{1983Ap&SS..89...89L,1985SvAL...11..145L,1993ApJ...414..712P,2003MNRAS.346...97N}. Observational studies indicate that most Type IIP SNe exhibit plateaus lasting approximately 80--120~d, with a characteristic duration of $\sim100$~d \citep{Faran2014MNRAS.442..844F,Sanders2015ApJ...799..208S}.

The plateau duration depends on the ejecta mass, progenitor radius, explosion energy, and radioactive heating \citep{1993ApJ...414..712P,Kasen2009ApJ...703.2205K,Martinez2022A&A...660A..42M}. At fixed opacity and recombination temperature, the analytical scaling $t_{\rm p}\propto M_{\rm ej}^{1/2}R_\star^{1/6}E_{\rm exp}^{-1/6}$ predicts longer plateaus for larger ejecta masses and progenitor radii or lower explosion energies \citep{1993ApJ...414..712P,Kasen2009ApJ...703.2205K}. Radioactive heating from the $^{56}$Ni--$^{56}$Co decay chain can further extend the plateau by sustaining ionisation and delaying the recession of the recombination front \citep{Kasen2009ApJ...703.2205K,Luc2013MNRAS.433.1745D,2025ApJ...978...35F,2025ApJ...990...60F}. Consequently, the plateau duration alone cannot uniquely determine the H-rich envelope mass because of degeneracies among the progenitor and explosion parameters \citep{2019MNRAS.483.1211K}.

SNe II with short plateaus of approximately 50--70~d are relatively rare and may provide important clues to the evolution of the H-rich envelope before explosion. Through detailed modelling of SNe~2006Y, 2006ai, and 2016egz, \citet{Hiramatsu2021ApJ...913...55H} demonstrated that short plateaus can arise from RSG progenitors with substantially reduced H-rich envelopes, potentially resulting from enhanced pre-explosion mass loss. These events may represent a transitional population between SNe IIL and IIb, suggesting that short plateau durations can be associated with substantial envelope stripping \citep[SNe 2020jfo and 2023ufx; ][]{Kilpatrick2023MNRAS.524.2161K, Tucker2024ApJ...976..178T}. However, the degeneracies affecting the plateau duration make it difficult to establish the underlying mass-loss mechanism from light-curve properties alone.

Independent constraints on progenitor evolution can be obtained from direct progenitor detections and studies of the surrounding stellar populations. Pre-explosion imaging has directly identified RSGs as the progenitors of numerous Type IIP SNe \citep{Smartt2004Sci...303..499S,Smartt2015PASA...32...16S}. These identifications can be strengthened by late-time observations confirming the disappearance of the progenitor stars \citep{Maund2009Sci...324..486M}, while studies of SN~2009ib and SN~2012ec highlight the importance of accounting for unresolved contamination \citep[see ][]{Zhao2025ApJ...992L..24Z}. Analyses of the surrounding stellar populations provide additional constraints on progenitor ages and evolutionary histories, as demonstrated for SN~2023ixf and SN~2024ggi \citep{Niu2023ApJ...955L..15N,Hong2024ApJ...977L..50H}. Nevertheless, the identification of an RSG progenitor does not necessarily imply a single-star evolutionary origin. Binary mass transfer and mergers can modify the final envelope structure and evolutionary lifetime while preserving an RSG appearance before explosion \citep{Zapartas2019A&A...631A...5Z,Zapartas2021A&A...645A...6Z}. In particular, binary interactions may delay the explosion relative to single-star expectations, making the age of the surrounding stellar population a useful diagnostic of progenitor evolution. For example, \citet{Niu2026arXiv260106577N} proposed a close-binary merger origin for the short-plateau Type IIP SN~2018gj based on a directly identified RSG progenitor, an unusually old local stellar population, and the observed short plateau.

\begin{figure}[!htbp]
\centering
    \includegraphics[width=\columnwidth]{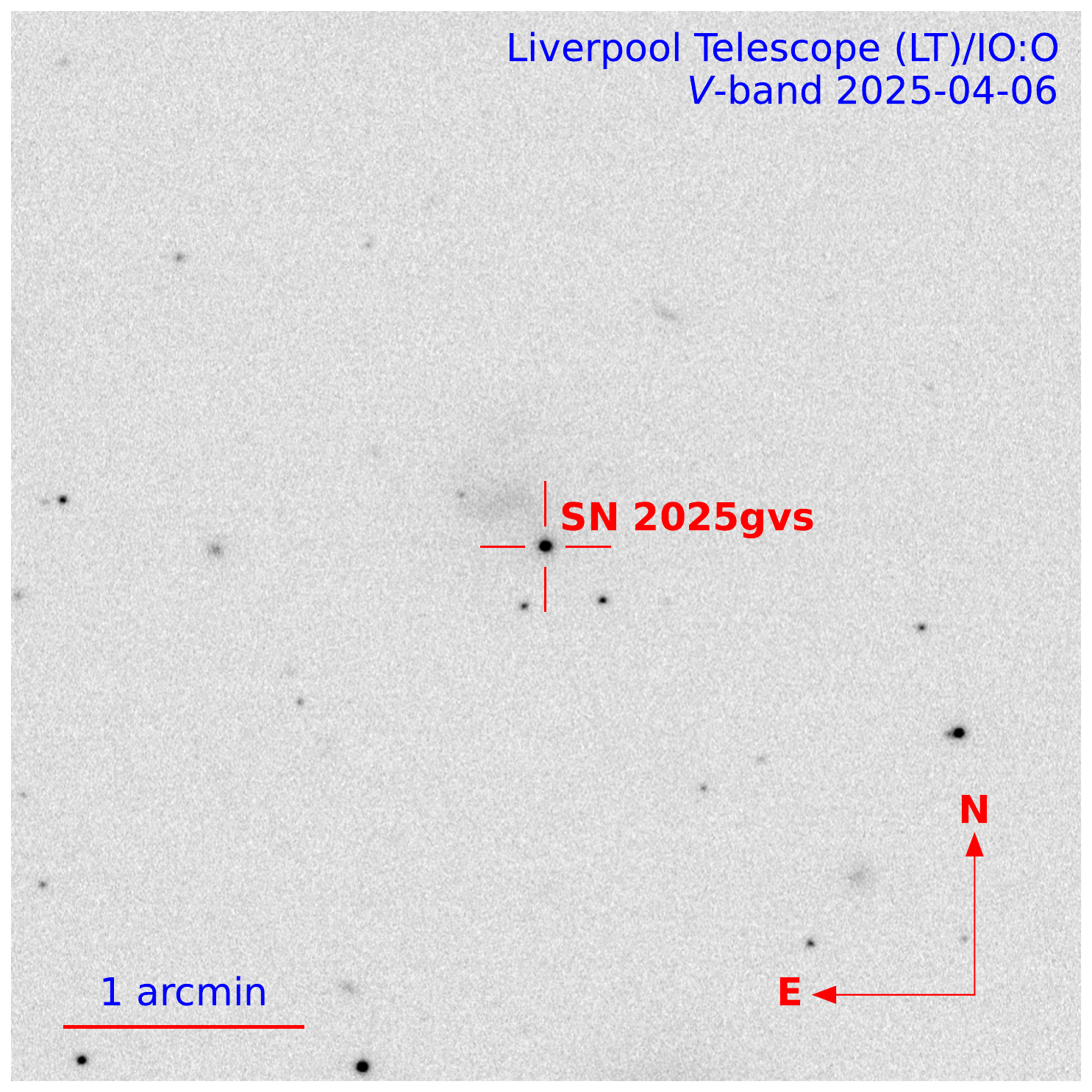}
    \caption{An image showing the location of SN 2025gvs, obtained on April 06, 2025, using the $V$-Vega filter with the Liverpool Telescope. The orientation and scale are included.}
    \label{fig:location}
\end{figure}

In this context, SN~2025gvs, a recently discovered Type\,IIP SN in the host galaxy UGC~10058, provides an opportunity to further investigate the diversity of plateau durations. The SN is located at $\alpha = 15^\mathrm{h}50^\mathrm{m}23^\mathrm{s}.398$ and $\delta = +25^\circ55'10''.030$ (J2000), as shown in Fig.~\ref{fig:location}. SN~2025gvs exhibits a relatively short plateau of approximately 72\,d, shorter than the typical duration of $\sim100$\,d but longer than those of the rare short-plateau SNe. This characteristic motivates a detailed photometric and spectroscopic investigation to constrain the explosion properties.

In this work, we present a comprehensive analysis of SN 2025gvs based on densely sampled multi-band photometry and a time series of optical spectra spanning from the early post-explosion phase to the onset of the nebular regime.
Section~\ref{section:Basic_information} presents the observations and basic parameters. Sections~\ref{section:photometry} and~\ref{section:spect} analyse the photometric and spectroscopic evolution, respectively, including light-curve modelling. 
Section~\ref{section:sum} summarises the main results and discusses the possible progenitor of SN~2025gvs.
Data reduction and supplementary materials are presented in Appendices~\ref{section:data} and~\ref{appendix:SpecInfo}.

\section{Basic information for SN 2025gvs}
\label{section:Basic_information}
\label{sec_SFH}

SN~2025gvs (also designated ATLAS25dpm) was discovered by the Asteroid Terrestrial-impact Last Alert System (ATLAS) on 2025 April 5.502 UT (MJD = 60770.510) and was subsequently reported by \citet{Tonry2025TNSTR1296....1T}. It was spectroscopically classified as a Type~II SN by \citet{Sand2025TNSCR1302....1S}. 
The last non-detection was obtained on 2025 April 4.49 UT (MJD = 60769.49) by ATLAS in the $c$ band, with a limiting magnitude of 17.7 AB mag. The first detection occurred on 2025 April 5.51 UT (MJD = 60770.51), also in the ATLAS $c$ band, at a magnitude of 17.589 AB mag. We estimate the explosion time as the midpoint between the last non-detection and the first detection. The uncertainty in the explosion epoch is taken as half of the interval between these two observations. Accordingly, we adopt an explosion epoch of MJD = $60770.0 \pm 0.5$ throughout this work. The adopted explosion epoch should be regarded as an approximate value, since the relatively shallow limiting magnitude of the last non-detection provides only a weak constraint. Consequently, the true explosion may have occurred slightly earlier than the adopted epoch. 

For the extinction correction, we adopt a Galactic colour excess of $E(B-V)_{\rm Gal}=0.050\pm0.005$ mag, corresponding to $A_V^{\rm Gal}=0.154\pm0.015$ mag \citep{Schlafly2011ApJ...737..103S}. The Galactic extinction values were retrieved from the NASA/IPAC Extragalactic Database (NED)\footnote{\url{https://ned.ipac.caltech.edu}}. We do not apply any correction for host-galaxy extinction because no significant Na~I~D absorption at the host-galaxy redshift is detected in the available spectra (see Sect. \ref{section:spectrasequence}). In addition, SN~2025gvs is located in the outer region of UGC~10058, suggesting that the host-galaxy reddening is likely to be small. We therefore adopt a total colour excess of $E(B-V)_{\rm tot}=0.050\pm0.005$ mag throughout this work. Nevertheless, the adopted total extinction should be regarded as a lower limit, since a modest host-galaxy reddening contribution cannot be completely excluded.

Throughout this work, we adopt a host-galaxy recession velocity of $2718\pm23~\mathrm{km\,s^{-1}}$, corrected for the influence of the Virgo Cluster, the Great Attractor, and the Shapley Supercluster \citep{Mould2000ApJ...529..786M}\footnote{\url{https://ned.ipac.caltech.edu/byname?objname=SN+2025gvs&hconst=67.8&omegam=0.308&omegav=0.692&wmap=4&corr_z=1}}. This corresponds to a redshift of $z=0.00907\pm0.00008$.
Adopting $H_0 = 73~\mathrm{km\,s^{-1}\,Mpc^{-1}}$ \citep{Spergel2007ApJS..170..377S, Zhang2022PASP..134g4201Z}, we derive a luminosity distance of $37.50\pm0.33~\mathrm{Mpc}$, corresponding to a distance modulus of $\mu = 32.87\pm0.02$ mag.

We estimated the gas-phase metallicity of the local region near SN~2025gvs utilizing the strong-line relations described in \citet{2013A&A...559A.114M}. We use the early phase spectrum of SN~2025gvs ($+1.46$~days, see Sect. \ref{section:spectrasequence}) and performed Gaussian fitting to the H$\alpha$, H$\beta$, [\ion{O}{III}]~$\lambda5007$, and [\ion{N}{II}]~$\lambda6583$ emission lines from the host galaxy to calculate the $\mathrm{O3N2}$ and $\mathrm{N2}$ indices \citep{Zhao2026arXiv260710671Z}. These measurements yielded values of $\mathrm{O3N2} = 1.56 \pm 0.09$ and $\mathrm{N2} = -1.16 \pm 0.09$. The corresponding gas-phase metallicities are $12+\log_{10}(\mathrm{O/H}) = 8.21 \pm 0.06$ for the $\mathrm{N2}$ index and $12+\log_{10}(\mathrm{O/H}) = 8.20 \pm 0.03$ for the $\mathrm{O3N2}$ index. Both methods produced consistent results, suggesting that the local environment of SN~2025gvs is metal-poor and likely resembles the environment of the Large Magellanic Cloud (LMC).

\begin{figure}[!htbp]
\begin{center}
\includegraphics[width=\linewidth]{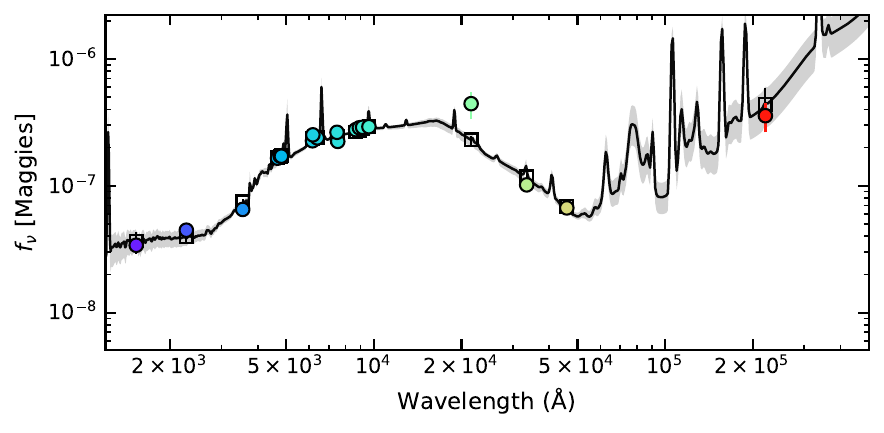}
\caption{SED fitting result of the host galaxy of SN~2025gvs. Photometric measurements are shown as circles, and the best-fitting model is shown as a solid black line. The grey region marks the $\pm3\sigma$ confidence interval.}
\label{fig:misc:hostsed}
\end{center}
\end{figure}
Detailed modelling of the global properties of the host galaxy was performed utilizing the \textsc{prospector} code \citep{Johnson2021ApJS..254...22J, Conroy2009ApJ...699..486C, Conroy2010ApJ...712..833C}. The photometric data were obtained from \textsc{blast}\footnote{The photometric data of the host galaxy can be found at \url{https://blast.scimma.org/transients/2025gvs/}, and were obtained by performing aperture photometry with an appropriate aperture size.}. The SED of the host galaxy covers the UV to infrared (IR) bands, providing robust constraints on the physical properties of the host galaxy. Therefore, we applied models for the star formation history and dust emission to fit the photometric data. The fitting results are presented in Fig.~\ref{fig:misc:hostsed}. The best-fit star formation rate  is $0.01_{-0.01}^{+0.03}\,\mathrm{M_\odot\,yr^{-1}}$. The total stellar mass of the host galaxy is $2.42_{-0.25}^{+0.42}\times10^{8}\,\mathrm{M_\odot}$. This low mass indicates that the host galaxy of SN~2025gvs is a star-forming dwarf galaxy. The best-fit stellar metallicity of the host galaxy is $\log(Z_{*}/Z_\odot)=-0.90_{-0.33}^{+0.16}$. These values indicate that the host galaxy of SN~2025gvs is metal-poor, which is consistent with the previous spectroscopic analysis. The dust emission profile of the host galaxy also presents a low polycyclic aromatic hydrocarbon (PAH) mass fraction of $Q_{\mathrm{PAH}}\approx1.012\%$, which is consistent with a low-metallicity environment.

\section{Photometry}
\label{section:photometry}

\subsection{Apparent magnitude light curves} 
\label{section:apparentphotometry}

\begin{figure}[ht]
    \centering
    \includegraphics[width=\columnwidth]{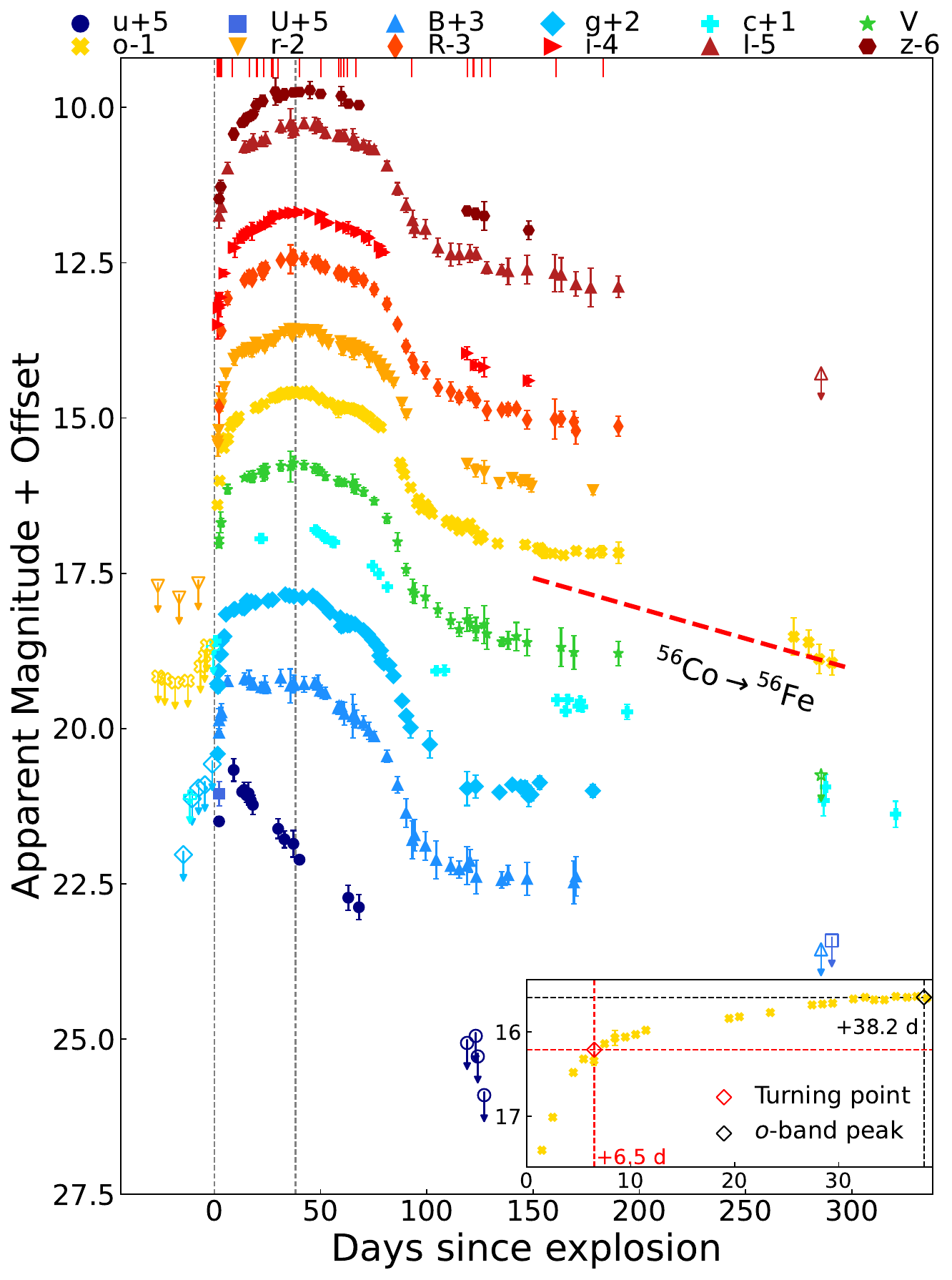}
    \caption{Multi-band light curves of SN\,2025gvs. Two dashed vertical lines mark the adopted explosion epoch and the time of $o$-band maximum, respectively. The inset in the lower right corner shows the first 40 d of the $o$-band light curve, highlighting the early-time rise behaviour. The epochs of spectroscopic observations are marked by solid red vertical lines at the top of the panel. Empty symbols with downward arrows denote upper limits. Constant offsets are applied to the light curves for clarity, with the corresponding values given in the legends. The magnitude uncertainties are generally smaller than the plotted symbols.}
    \label{fig:light_curve}
\end{figure}

We monitored the photometric evolution of SN~2025gvs for approximately 320~d after the explosion, with the densest temporal coverage obtained during the first 200~d. The optical light curves are presented in Fig.~\ref{fig:light_curve}. 
SN~2025gvs exhibits a clear wavelength dependence in its early photometric evolution. In the $u$ band, SN~2025gvs reaches maximum before $t=9$~d and subsequently fades rapidly, although the exact peak epoch is poorly constrained by the available sampling. In the $B$ band, SN~2025gvs peaks at $t\sim6$~d and subsequently maintains a relatively constant brightness. 
In contrast, SN~2025gvs initially brightens rapidly in the $gcVorRiIz$ bands, with brightening rates of approximately 20--42~mag (100 d)$^{-1}$. Within the first 10~d, the light curves transition from this initial steep rise to a more gradual brightening phase. Specifically, the turning points occur at $t=6.2$~d in $V$ band ($16.15$~mag), $t=6.5$~d in $o$ band ($16.21$~mag), and $t=9.1$~d in $r$ band ($16.05$~mag). Following these turning points, the brightening rates decrease substantially to approximately 0.9--2.0~mag (100 d)$^{-1}$. SN~2025gvs subsequently reaches maximum light at approximately 35--42~d, with peak apparent magnitudes of $V=15.72$, and $o=15.59$. In the $o$ band, this corresponds to a brightening of approximately 0.62~mag from the turning point to maximum light. 
Such wavelength-dependent evolution is commonly observed in Type~IIP SNe during the recombination phase \citep[e.g. SNe 1999em, 2000cb, 2005cs, 2012aw, 2023ixf, and 2024ggi;][]{Kilpatrick2023MNRAS.524.2161K,2024ApJ...971L...2C}. 
This wavelength-dependent evolution is consistent with the cooling of the expanding ejecta and the resulting redistribution of the spectral energy distribution towards longer wavelengths \citep{Faran2019ApJ...879...20F}, as further supported by the less pronounced rise in the bolometric light curve of SN~2025gvs (Sect.~\ref{sect:Bol}).

Similar photometric behaviour was reported for SN~2012aw by \cite{Bose2013MNRAS.433.1871B}, who interpreted the local minima and subsequent brightening in the $VRI$ bands as possible signatures of the transition from the adiabatic cooling phase to the hydrogen recombination phase. Although no pronounced local minimum is observed in SN~2025gvs, the transition from rapid to gradual brightening may be associated with a similar physical process. The well-resolved two-stage rise of SN~2025gvs highlights the importance of densely sampled early-time photometry for investigating the transition towards the recombination phase.

As shown in Fig.~\ref{fig:light_curve}, the $r$-band light curve of SN~2025gvs exhibits a gradual decline after maximum light, which we interpret as part of the plateau phase. The decline rate during this phase is 1.17~mag~(100~d)$^{-1}$ in the $r$ band and ranges from 1.10 to 2.40~mag~(100~d)$^{-1}$ in the other bands, except for the $B$ band, which declines more rapidly at 2.89~mag~(100~d)$^{-1}$. Following the plateau, SN~2025gvs undergoes a steep decline at rates of 5.4--10.2~mag~(100~d)$^{-1}$ before entering the nebular phase.

To distinguish the plateau duration from the plateau-to-tail transition epoch, we follow the approach adopted by \citet{2026PASP..138b4204D} and measure the interval between the rise and decline breaks. In the $R$ band, the rise break occurs at $t\sim12$~d, marking the transition from the initial rapid rise to the subsequent slower brightening, while the decline break occurs at $t\sim84$~d. The resulting interval is 72~d. We therefore adopt approximately 72~d as the plateau duration of SN~2025gvs under this definition, shorter than the typical durations of $\sim80$--100~d reported for Type~IIP SNe \citep{Anderson2014,Faran2014MNRAS.442..844F}. The relatively short plateau is also evident in Fig.~\ref{fig:Absolute_magnitude}, where SN~2025gvs begins its transition to the radioactive-decay tail earlier than most of the comparison Type~IIP SNe.

Following the end of the plateau, the light curve of SN~2025gvs exhibits a decline rate at $t\sim90$--140~d broadly comparable to that observed in the radioactive-decay tails of typical Type~IIP SNe.
At later epochs, the light curve appears to exhibit a broad bump at $t\sim150$--250~d, which may indicate an additional luminosity contribution from ejecta--CSM interaction. Enhanced mass loss prior to the explosion could have produced a dense shell or a structured CSM distribution at larger radii. As the expanding ejecta encountered this material, the resulting interaction could have converted part of the ejecta kinetic energy into radiation, producing the apparent bump \citep{Moriya2013MNRAS.435.1520M,Andrews2018MNRAS.477...74A}. Once the shock propagated beyond the denser CSM into a lower-density region, the interaction luminosity could have diminished, allowing the light curve to return towards a radioactive-decay-dominated tail.

Alternatively, the flattening observed in the light curve of SN~2025gvs at $t\sim140$--170~d may be partly explained by the ``plateau-tail'' effect, in which residual radiative energy stored in the ejecta gradually diffuses outwards \citep{Utrobin2007A&A...461..233U}. Similar behaviour has been observed in several Type~IIP SNe, including SNe~1999em, 2009N, and 2005cs \citep{Elmhamdi2002PhotometryAS,takats_2009N,Pastorello2009MNRAS.394.2266P}. During this interval, the measured $V$-band decline rate of $\gamma_V=0.72\pm0.11$ mag (100 d)$^{-1}$ is slower than the $^{56}$Co decay rate of 0.98 mag (100 d)$^{-1}$, suggesting a possible contribution from residual radiative energy. At later epochs ($t\sim240$--270~d), the steeper $o$-band decline rate of $\gamma_o=2.56\pm0.56$ mag (100 d)$^{-1}$ may reflect increasing $\gamma$-ray escape as the ejecta expand. However, the lack of infrared observations prevents a reliable assessment of possible flux redistribution towards longer wavelengths, while the available late-time spectra provide insufficient evidence to confirm or rule out ongoing CSM interaction. Consequently, the physical origin of the apparent late-time bump remains uncertain.

\subsection{Absolute magnitude light curves}
\begin{figure}[ht]
    \centering
    \includegraphics[width=\columnwidth]{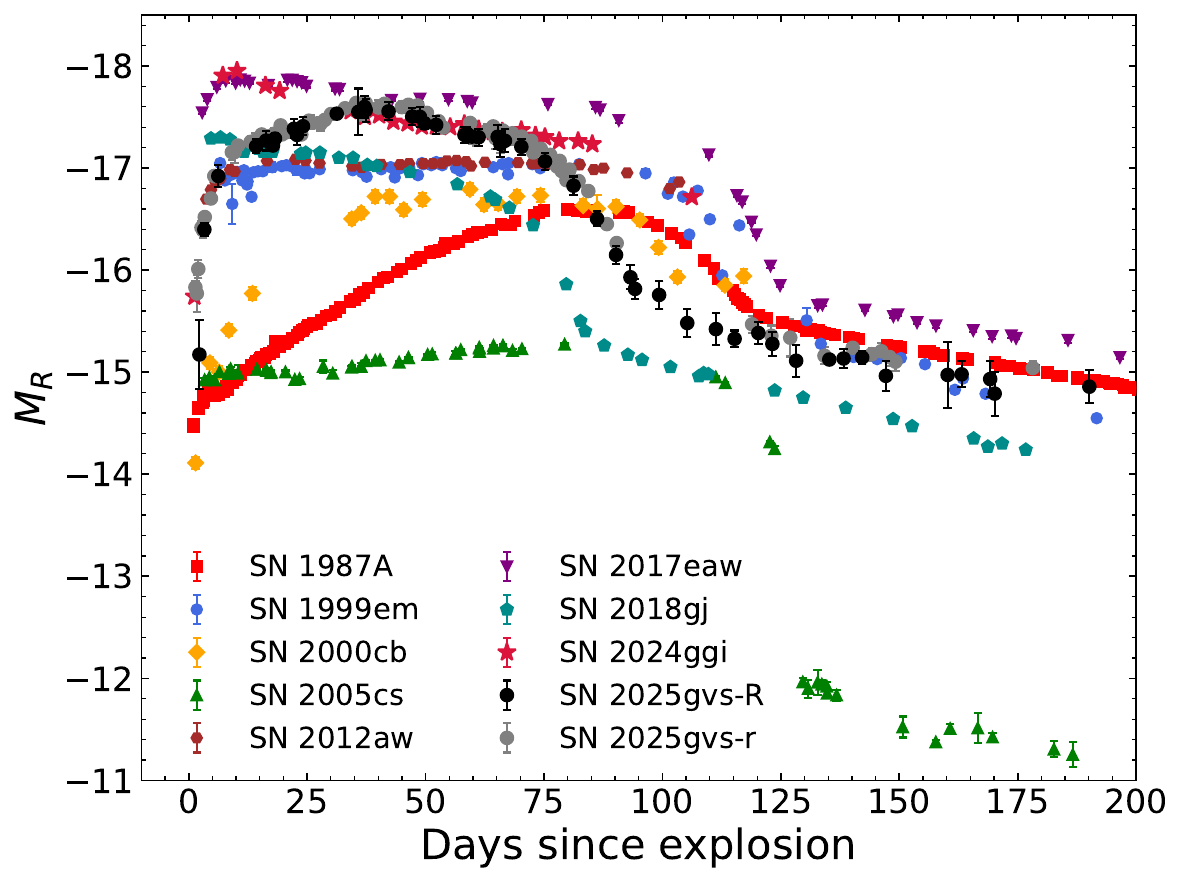} 
    \caption{Absolute $R$-band light curves of SN~2025gvs and the comparison sample of Type~II SNe. The $r$-band light curves of SNe~2017eaw and 2024ggi are shown in place of $R$. All data have been corrected for extinction, transformed to the Vega system, and converted to absolute magnitudes.}
    \label{fig:Absolute_magnitude}
\end{figure}

In this work, we compiled a sample of well-studied Type~II SNe to provide a reference for interpreting the photometric and spectroscopic evolution of SN~2025gvs. The comparison sample is listed in Table~\ref{tab:SNe_II}. It includes the prototypical Type~IIP SNe~1999em and 2017eaw, the low-luminosity Type~IIP SN~2005cs, the short-plateau Type~II SN~2018gj, and the long-plateau Type~IIP SN~2012aw. The sample also includes SN~2024ggi, with well-sampled early-time photometric evolution, the long-rising Type~II SN~2000cb, and the peculiar Type~II SN~1987A, characterised by a prolonged rise to maximum light.
These objects span a broad range of photometric and spectroscopic properties, allowing the early-time rise, plateau evolution, colour evolution, and spectral development of SN~2025gvs to be placed into the broader context of Type~II SNe. A comparison of the absolute $R$-band light curves of the selected Type~II SNe is presented in Fig.~\ref{fig:Absolute_magnitude}.

SN~2025gvs reaches a peak absolute magnitude of $M_R=-17.59\pm0.03$~mag, making it relatively luminous among the comparison sample. Its peak luminosity is higher than those of SNe~1987A, 2000cb, 2005cs, 1999em, 2012aw, and 2018gj, but remains below those of SNe~2017eaw and 2024ggi. However, the luminosity at the onset of the plateau is comparable to those of SNe~1999em and 2012aw, suggesting that the relatively high peak brightness is associated with the prolonged brightening during the plateau rather than a uniformly more luminous plateau.

In terms of plateau duration, SN~2025gvs exhibits an earlier plateau-to-tail transition than SNe~1999em, 2012aw, and 2017eaw, indicating a relatively short plateau, comparable to that of the short-plateau Type~IIP SN~2018gj. During the nebular phase, its luminosity is comparable to those of SNe~1987A, 1999em, and 2017eaw, with absolute magnitudes of approximately $-16$ to $-15$~mag.
A very distinctive feature of SN~2025gvs is the pronounced two-stage rise observed in most of the redder-band light curves. Following an initial rapid rise, the brightness continues to increase gradually, reaching a broad maximum at $t\sim40$~d. In the $R$ band, this gradual brightening amounts to approximately 0.7~mag. The light curves subsequently decline towards the nebular tail. This behaviour contrasts with the nearly flat plateaus of SNe~1999em and 2012aw and the much more extended rise of SN~1987A. Although continued brightening during the plateau is also observed in SN~2005cs, the effect is substantially more pronounced in SN~2025gvs.

\subsection{Colour evolution}
\label{section:Colour_evolution}

\begin{figure}[!htbp]
\centering
\includegraphics[width=1.0\linewidth]{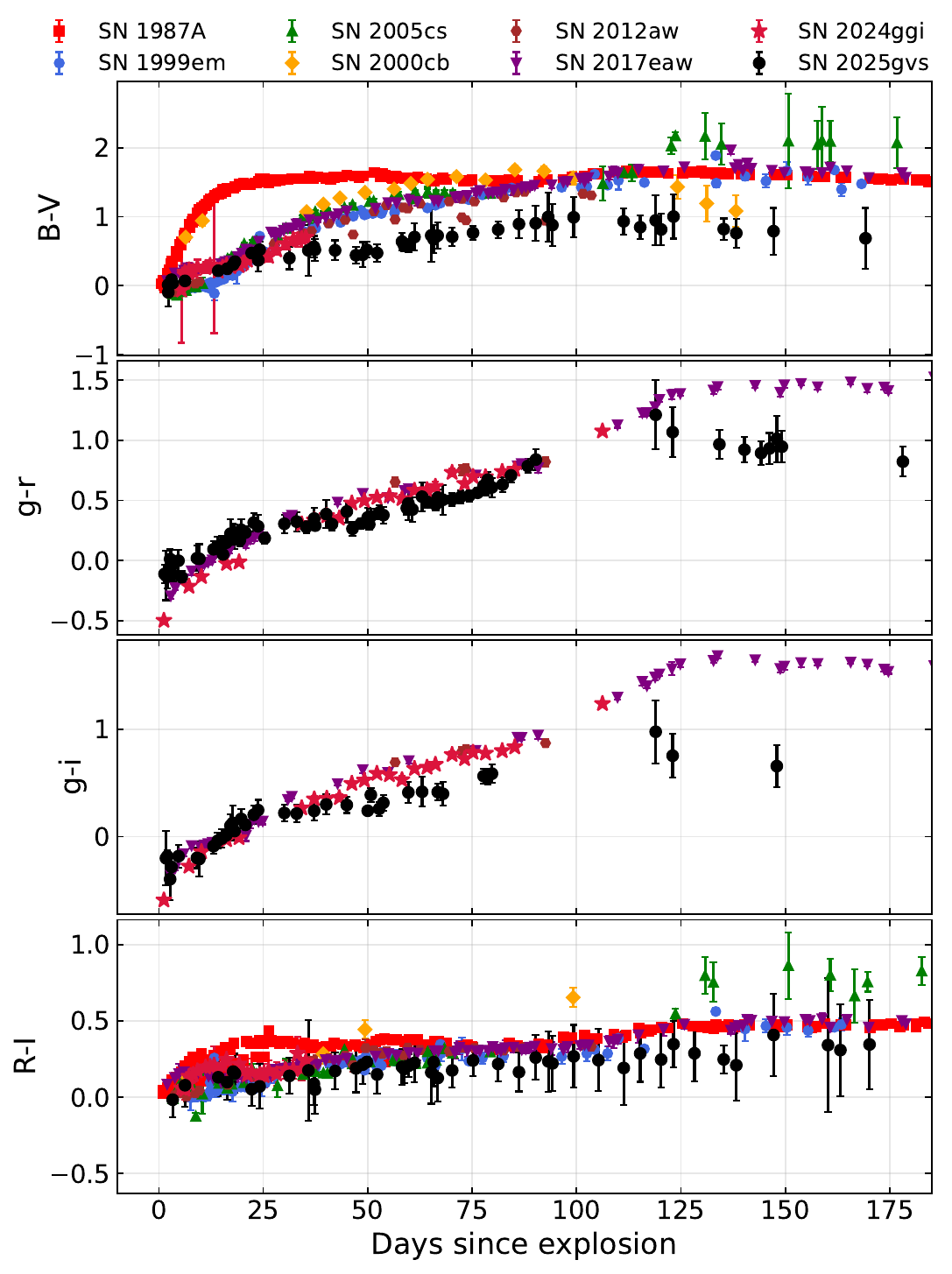} 
    \caption{Colour evolution of SN~2025gvs compared with a sample of SNe~II. From top to bottom, the panels show the $B-V$, $g-r$, $g-i$, and $R-I$ colour evolution. The colour curves are corrected for Galactic extinction.}
    \label{fig:colour_evolution}
\end{figure}

The intrinsic colour evolution of SN~2025gvs, together with that of a comparison sample of Type~II SNe, is presented in Fig.~\ref{fig:colour_evolution}. During the first $\sim25$\,d, SN~2025gvs exhibits an overall rapid reddening, with $B-V$ increasing from approximately 0 to 0.5\,mag. This early evolution is consistent with rapid cooling of the expanding ejecta, which shifts the spectral energy distribution towards longer wavelengths, while increasing line blanketing further suppresses the blue flux \citep{2008MNRAS.383...57D, 2018MNRAS.476.4592D}. Its early colours are broadly consistent with those of normal Type~IIP SNe, including SNe~1999em, 2012aw, 2017eaw, and 2024ggi. In contrast, the long-rising SNe~1987A and 2000cb are substantially redder at comparable epochs, reaching $B-V\approx1.5$ and 1.0\,mag, respectively, before $t=25$\,d. Thus, despite its prolonged rise in the redder bands, SN~2025gvs initially resembles normal Type~IIP SNe more closely in colour than these long-rising events.

At $t=25$--50\,d, the colour evolution flattens, with $B-V$, $g-r$, and $g-i$ remaining nearly constant at approximately 0.5, 0.3, and 0.25\,mag, respectively. This flattening suggests a slowing of the photospheric cooling, although the colours also depend on the evolving line opacity. The onset of this phase approximately coincides with the epoch when the redder-band light curves approach maximum light. Over the same interval, most comparison SNe continue to redden, whereas SN~2025gvs develops a systematic blue offset, particularly in $B-V$. SN~1987A also shows relatively flat colour evolution but remains substantially redder. In contrast, $R-I$ continues to increase gradually, reaching approximately 0.24\,mag by $t\simeq50$\,d.

From $t=50$\,d to $t=120$\,d, SN~2025gvs resumes a gradual redward evolution, consistent with continued cooling and recombination of the ejecta, together with increasing line blanketing at shorter wavelengths \citep{2008MNRAS.383...57D, 2018MNRAS.476.4592D}. Over this interval, $B-V$ increases from approximately 0.5 to 1.0\,mag, while $g-r$ and $g-i$ reach approximately 1.2 and 1.0\,mag, respectively. Despite this renewed reddening, its $B-V$ colour remains systematically bluer than those of the comparison SNe from $t=25$\,d onward. During the photospheric phase, this persistent offset suggests a higher photospheric temperature and/or weaker line blanketing in the blue bands. 

After $t=120$\,d, the colours turn blueward as SN~2025gvs approaches the nebular phase. By $t=170$\,d, $B-V$ and $g-r$ decrease to approximately 0.7 and 0.9\,mag, respectively, with $g-i$ showing a similar trend. In contrast, $R-I$ remains nearly constant at approximately 0.2\,mag during this later evolution. At these epochs, broad-band colours no longer provide a simple measure of photospheric temperature. As the continuum optical depth decreases, changes in the relative contributions of the continuum and emission lines can drive the colour evolution \citep{2011MNRAS.410.1739D}. The observed blueward trend may therefore reflect the evolving nebular spectrum rather than an increase in the ejecta temperature.

\subsection{Pseudo-bolometric light curves} 
\label{sect:Bol}

\begin{figure}[!htbp]
\centering
\includegraphics[width=\columnwidth]{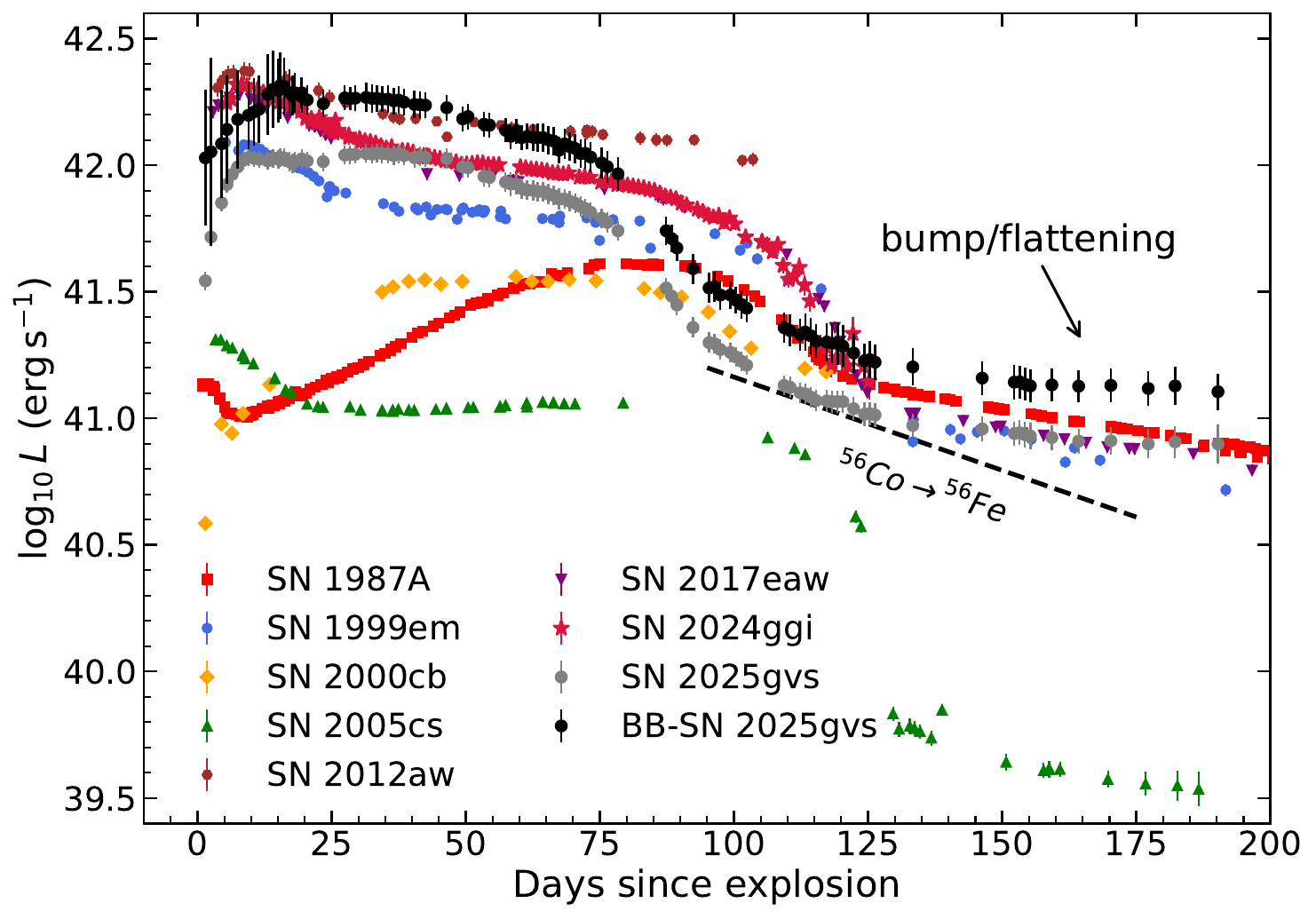} 
    \caption{Pseudo-bolometric light curve of SN~2025gvs compared with those of other Type~II SNe. Black filled circles indicate the blackbody-fit luminosities of SN~2025gvs, while the grey dashed line marks the decline expected for complete thermalisation of the energy released by $^{56}$Co decay within the ejecta.}
    \label{fig:Lbol}
\end{figure}

Using the available optical photometry and the \texttt{SuperBol}\footnote{\url{https://github.com/mnicholl/superbol}} code \citep{Nicholl_2018}, we constructed the pseudo-bolometric light curve of SN~2025gvs from the optical bands. At epochs with incomplete coverage in individual filters, the missing fluxes were estimated by extrapolating from the available photometric data. For consistency, the pseudo-bolometric light curves of the comparison SNe listed in Table~\ref{tab:SNe_II} were constructed over the $U/u$--$I/i$ wavelength range. The resulting pseudo-bolometric light curves are presented in Fig.~\ref{fig:Lbol}. 
The fluxes in unobserved bands were also extrapolated to construct a more complete spectral energy distribution, from which blackbody fits were performed for SN~2025gvs. The corresponding blackbody-fit luminosities are shown as black filled circles in Fig.~\ref{fig:Lbol}. The uncertainties in these estimates are relatively large at early epochs because of the limited photometric coverage and, in particular, the lack of ultraviolet and infrared observations, which makes the extrapolated blackbody contribution poorly constrained.
These uncertainties are particularly important at early epochs, where the blackbody fits are poorly constrained by the limited wavelength coverage.

The pseudo-bolometric light curve of SN~2025gvs reaches a peak luminosity of approximately $L_{\rm peak}\sim1.11\times10^{42}\,\mathrm{erg~s^{-1}}$, comparable to that of SN~1999em. The peak luminosity of SN~2025gvs is substantially higher than those of SNe~1987A, 2000cb, and 2005cs, but lower than those of SNe~2012aw, 2017eaw, and 2024ggi.
During the nebular phase, the ejecta becomes increasingly transparent as the photosphere recedes into the inner regions. The luminosity at these late epochs is predominantly powered by the radioactive decay chain $^{56}$Ni $\rightarrow$ $^{56}$Co $\rightarrow$ $^{56}$Fe. The resulting $\gamma$-rays deposit energy in the expanding ejecta through Compton scattering, which is subsequently reprocessed into emission at optical and longer wavelengths.
The radioactive nickel mass can therefore be estimated by comparing the late-time pseudo-bolometric luminosity of SN~2025gvs with that of SN~1987A, provided that the $\gamma$-ray trapping and spectral energy distributions are sufficiently similar. Following \citet{Spiro14}, we use
\begin{equation}
 M(^{56}Ni) = M(^{56}Ni)_{\text{SN 1987A}} \times \frac{L_\mathrm{SN}(t)}{L_{\text{SN 1987A}}(t)} 
\end{equation}
where $L_{\mathrm{SN}}(t)$ and $L_{\mathrm{SN~1987A}}(t)$ denote the pseudo-bolometric luminosities measured at the same epoch using identical filter coverage. We adopt $M(^{56}\mathrm{Ni})_{\mathrm{SN~1987A}}=0.075\pm0.005\,M_{\odot}$ \citep{Arnett1996SupernovaeAN}. As shown in Fig.~\ref{fig:light_curve}, the optical light curve of SN~2025gvs appears to exhibit a broad bump after approximately 125~d, potentially associated with ejecta--CSM interaction (see Sect.~\ref{section:apparentphotometry}). To minimise possible contamination from this additional luminosity contribution, we restrict the comparison to $t\sim90$--125~d (see Fig. \ref{fig:Lbol}). Applying the luminosity scaling over this interval yields an estimated $^{56}$Ni mass of $M(^{56}\mathrm{Ni})=0.046\pm0.010\,M_{\odot}$. The inferred $^{56}$Ni mass is broadly consistent with the values obtained from our independent light-curve modelling (see Sects.~\ref{sec:MOSFiT} and \ref{sec:redback}), despite differences in the adopted methods. 

\subsection{Bolometric light-curve modelling}
\label{sec:MOSFiT}

\begin{figure}[ht]
    \centering
    \includegraphics[width=\columnwidth]{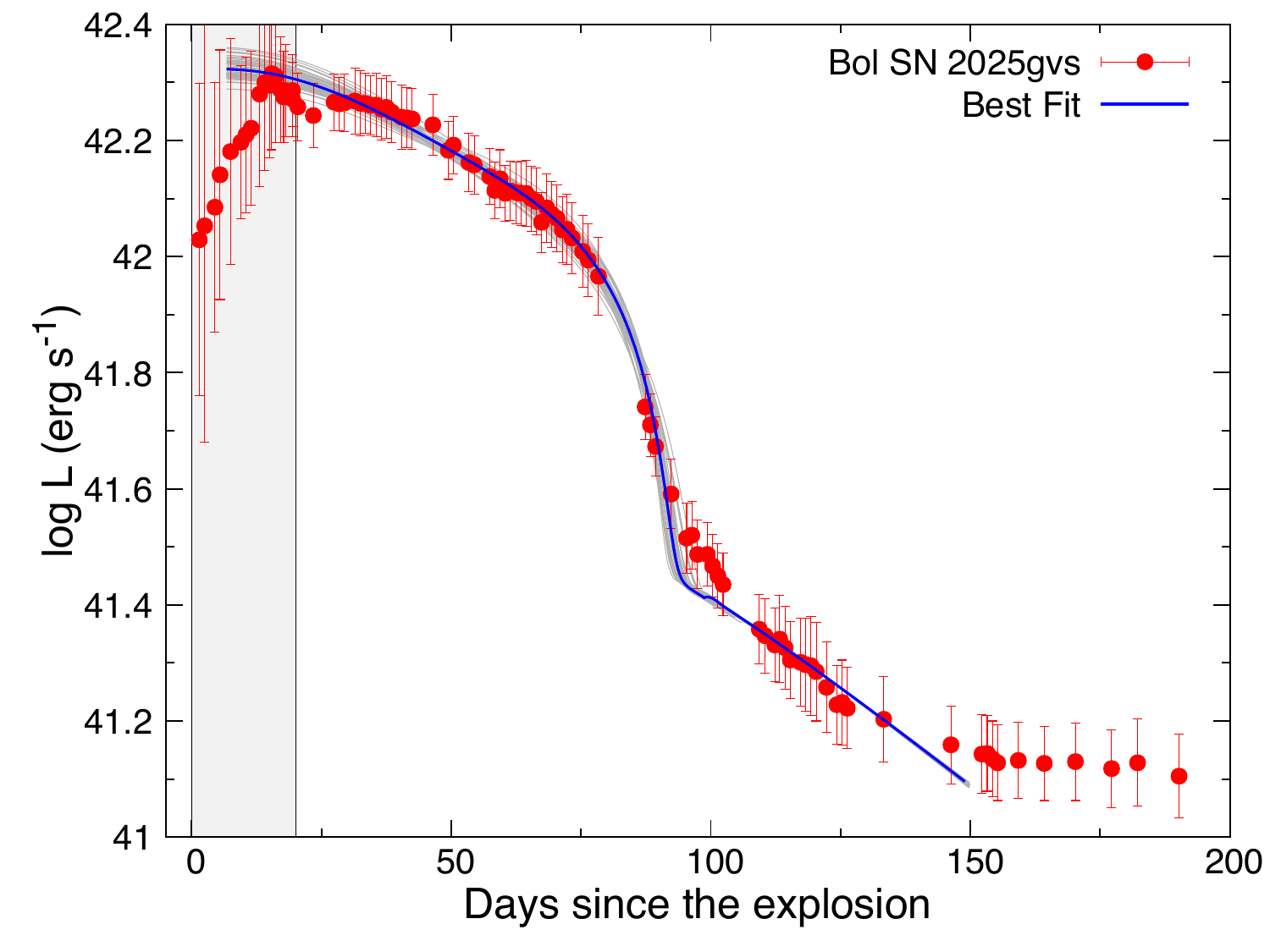} 
    \caption{Bolometric light curve of SN~2025gvs with the 50 best-fit LC2 model light curves following \cite{2020MNRAS.496.3725J}. The early phase (grey region) is excluded from the modelling because the shell component is not considered.}
    \label{fig:LC3}
\end{figure}

We apply the semi-analytical LC2 framework\footnote{\url{http://titan.physx.u-szeged.hu/~nagyandi/LC2/}} of \citet{Nagy_2014} to the bolometric evolution of SN~2025gvs to constrain the progenitor properties. We use the implementation of \citet{2020MNRAS.496.3725J}\footnote{\url{https://github.com/Hydralisk24/Science/tree/master/SN-LC-MCMC}}, which incorporates a Markov chain Monte Carlo (MCMC) fitting scheme.
The ejecta are assumed to be spherically symmetric and homologously expanding, with a uniform-density inner core surrounded by an envelope whose density decreases exponentially. 
Following \citet{2020MNRAS.496.3725J}, only the core component is included in the calculation. The early-time emission is therefore excluded from the fitting, owing to both the omission of the shell component in the model and the relatively large observational uncertainties at these epochs. In addition, the light curve exhibits an apparent flattening and a possible bump after $t\sim125$~d, potentially indicating an additional luminosity contribution from ejecta--CSM interaction (see Sect.~\ref{section:apparentphotometry}). To minimise the influence of this possible additional energy source, we restrict the fitting to observations obtained between $t=20$ and 125~d.
The free parameters are the progenitor radius ($R_0$), ejecta mass ($M_{\rm ej}$), kinetic energy ($E_{\rm k}$), and thermal energy ($E_{\rm th}$), while the recombination temperature and Thomson scattering opacity are fixed at 6000 K and 0.3~cm$^2$~g$^{-1}$, respectively. 
The plateau luminosity is primarily controlled by $M_{\rm ej}$, $R_0$, and $E_{\rm k}$, whereas the late-time evolution depends mainly on the $^{56}$Ni mass and $\gamma$-ray leakage.
The $^{56}$Ni mass is determined from a separate fit to the radioactive tail as a function of the $\gamma$-ray leakage parameter and is subsequently assigned through this relation in the main MCMC fit.
The 50 best-fitting model curves are shown together with the observed bolometric light curve in Fig.~\ref{fig:LC3}, with the corresponding best-fitting parameters and their $2\sigma$ uncertainties listed in Table~\ref{tab:LC3}. The model reproduces the plateau, the subsequent decline, and the nebular-phase evolution reasonably well.

The semi-analytical modelling yields an ejecta mass of $M_{\rm ej}=7.60^{+0.37}_{-1.00}~M_\odot$ and a kinetic energy of $E_{\rm k}=2.39^{+0.56}_{-0.26}\times10^{51}$ ergs. The inferred $^{56}$Ni mass is $M_{\rm Ni}=0.043~M_\odot$, which lies within the range estimated from the pseudo-bolometric light curve in Sect.~\ref{sect:Bol}. The initial radius and thermal energy are strongly degenerate with other model parameters, resulting in relatively weak constraints on these quantities. 
The kinetic energy inferred for SN~2025gvs is relatively high compared with the typical values reported for Type~IIP SNe. For comparison, hydrodynamical modelling of a sample of Type~II SNe gives a median explosion energy of approximately $0.6\times10^{51}$ ergs \citep{Martinez_2022}. This difference may partly reflect the simplified assumptions inherent in the semi-analytical framework, which can affect the inferred explosion energy.

\subsection{Modelling the multi-band light curves with the \texttt{Redback} framework}
\label{sec:redback}

\begin{figure}[ht]
    \centering 
    \includegraphics[width=\columnwidth]{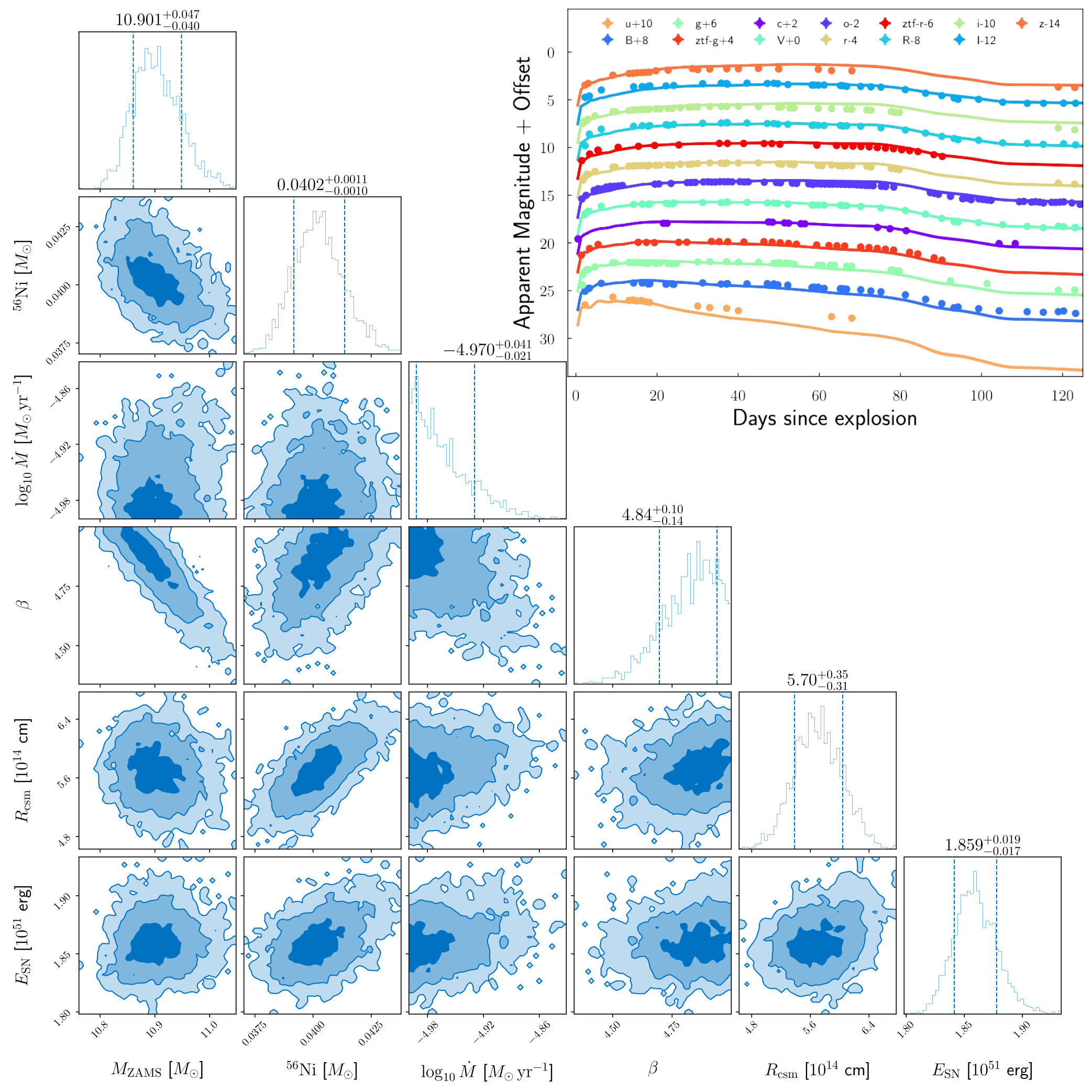}
    \caption{Multi-band light-curve modelling of SN~2025gvs using the TypeII\_surrogate model implemented in \texttt{Redback}. The corresponding corner plot illustrates the posterior distributions and parameter correlations from the MCMC sampling, with the inferred parameters summarised in Table~\ref{tab:redback}.}
    \label{fig:redback}
\end{figure}

We fit the multiband photometry of SN~2025gvs using the Type~II SN surrogate model developed by \citet{Sarin2025MNRAS.544.2653S} and implemented in \texttt{Redback}. The surrogate was trained on a grid of 228,016 radiation-hydrodynamic models calculated by \citet{Moriya2023PASJ...75..634M} using \textsc{STELLA} \citep{Blinnikov1993A&A...273..106B,Blinnikov2000ApJ...532.1132B,Blinnikov2006A&A...453..229B}. The model grid spans six parameters: the zero-age main-sequence mass ($M_{\rm ZAMS}$), the $^{56}$Ni mass ($M_{\rm Ni}$), the logarithm of the wind mass-loss rate ($\log_{10}[\dot{M}/(\mathrm{M_\odot\,yr^{-1}})]$), the wind acceleration parameter ($\beta$), the outer radius of the CSM ($R_{\rm csm}$), and the explosion energy ($E_{\rm sn}$). The grid includes compact CSM produced by pre-explosion mass loss, with outer radii of $(1$--$10)\times10^{14}$~cm, which differs from the more distant CSM potentially responsible for the late-time bump in SN~2025gvs. We therefore restrict the fitting to the observations obtained at $t=0$--125~d, excluding the later evolution potentially affected by additional CSM interaction.

The training grid assumes solar-metallicity RSG progenitors, whereas the host-galaxy SED fitting favours a subsolar global stellar metallicity (see Sect.~\ref{sec_SFH}). Although the global metallicity does not necessarily represent the local progenitor environment, this difference introduces a potential systematic uncertainty. Because metallicity is fixed in the model grid, the inferred parameters are conditional on the assumption of solar metallicity. In particular, the credible interval for $M_{\rm ZAMS}$ does not account for the systematic uncertainty arising from the dependence of the pre-explosion stellar structure on progenitor metallicity. Nevertheless, the light-curve fitting provides useful constraints on the progenitor, explosion, and CSM properties of SN~2025gvs. We fix the explosion epoch at $t_0=60770.0$~MJD and adopt fixed values for the extinction and distance.

Following \citet{Sarin2025MNRAS.544.2653S}, an additional systematic uncertainty of $\sigma_{\rm sys}=0.167$~mag is included to account for systematic contributions to the photometric uncertainties. The relatively small formal uncertainties returned by the fit should therefore be treated with caution, as they primarily describe the statistical constraints within the surrogate model and do not encompass potential systematic uncertainties. 
The posterior distributions are obtained through Bayesian sampling, with the adopted priors and resulting parameter constraints listed in Table~\ref{tab:redback}. The corresponding corner plot and multi-band light-curve fit are presented in Fig.~\ref{fig:redback}. Despite the model-dependent nature of the inferred parameters, the best-fitting solution provides physically plausible constraints that can be compared with the observed properties of SN~2025gvs and the results from the independent bolometric light-curve modelling. Such comparisons offer useful insight into the progenitor and circumstellar environment, while the individual parameter values should not be interpreted as direct measurements.

The modelling favours a relatively low-mass progenitor, with $M_{\rm ZAMS}=10.90^{+0.05}_{ -0.04}~M_{\odot}$, and an explosion energy of $E_{\rm sn}=1.86^{+0.02}_{ -0.02}\times10^{51}$~erg. The inferred progenitor mass lies within the range generally reported for Type~IIP SN progenitors, approximately $8$--$16~M_{\odot}$ \citep{ Smartt2009ARA&A..47...63S, Smith2011MNRAS.412.1522S}. This relatively low progenitor mass is also broadly compatible with the ejecta mass of $M_{\rm ej}=7.60^{+0.37}_{-1.00}~M_{\odot}$ inferred from the semi-analytical bolometric light-curve modelling in Sect.~\ref{sec:MOSFiT}, considering the mass lost before the explosion and the mass of the compact remnant.
Mass loss is expected during the late evolution of massive-star progenitors prior to CCSNe \citep{Smith2014ARA&A..52..487S}. 
For SN~2025gvs, the fitting yields a wind mass-loss rate of $\log_{10}[\dot{M}/(M_{\odot}\,\mathrm{yr}^{-1})]=-4.97^{+0.04}_{ -0.02}$, a wind acceleration parameter of $\beta=4.84^{+0.10}_{ -0.14}$, and a CSM outer radius of $R_{\rm csm}=5.70^{+0.35}_{ -0.31}\times10^{14}$~cm. The inferred mass-loss rate is relatively low, while $\beta$ approaches the upper boundary of the adopted prior, indicating that the model favours a steep radial decline in the CSM density. Consequently, the inferred $R_{\rm csm}$ is weakly constrained and should be interpreted with caution. Overall, the results suggest a limited contribution from CSM interaction to the fitted light curves.
This interpretation is independently supported by the earliest spectrum, obtained at $t=+1.46$~d, in which no characteristic flash-ionisation features are detected. The absence of such features indicates that SN~2025gvs shows no evidence for significant interaction between the SN ejecta and a dense CSM at early times (see Sect.~\ref{section:spectrasequence}), consistent with the negligible CSM contribution inferred from the multi-band light-curve modelling.

The inferred $^{56}$Ni mass of $0.040^{+0.001}_{-0.001}~M_{\odot}$ is broadly consistent with the late-time estimate of $0.046\pm0.010~M_{\odot}$ derived from comparison with SN~1987A in Sect.~\ref{sect:Bol}. The semi-analytical LC2 model, applied to the bolometric light curve presented in Sect.~\ref{sec:MOSFiT}, yields a similar value of $M_{\rm Ni}=0.0432~M_{\odot}$. All three estimates fall within the range of $0.002$--$0.085~M_{\odot}$ reported for Type~IIP SNe \citep{Martinez2019A&A...629A.124M}.

\section{Spectroscopy}
\label{section:spect}

\subsection{Spectral sequence}
\label{section:spectrasequence}

\begin{figure}[!htbp]
\begin{center}
\includegraphics[width=\linewidth]{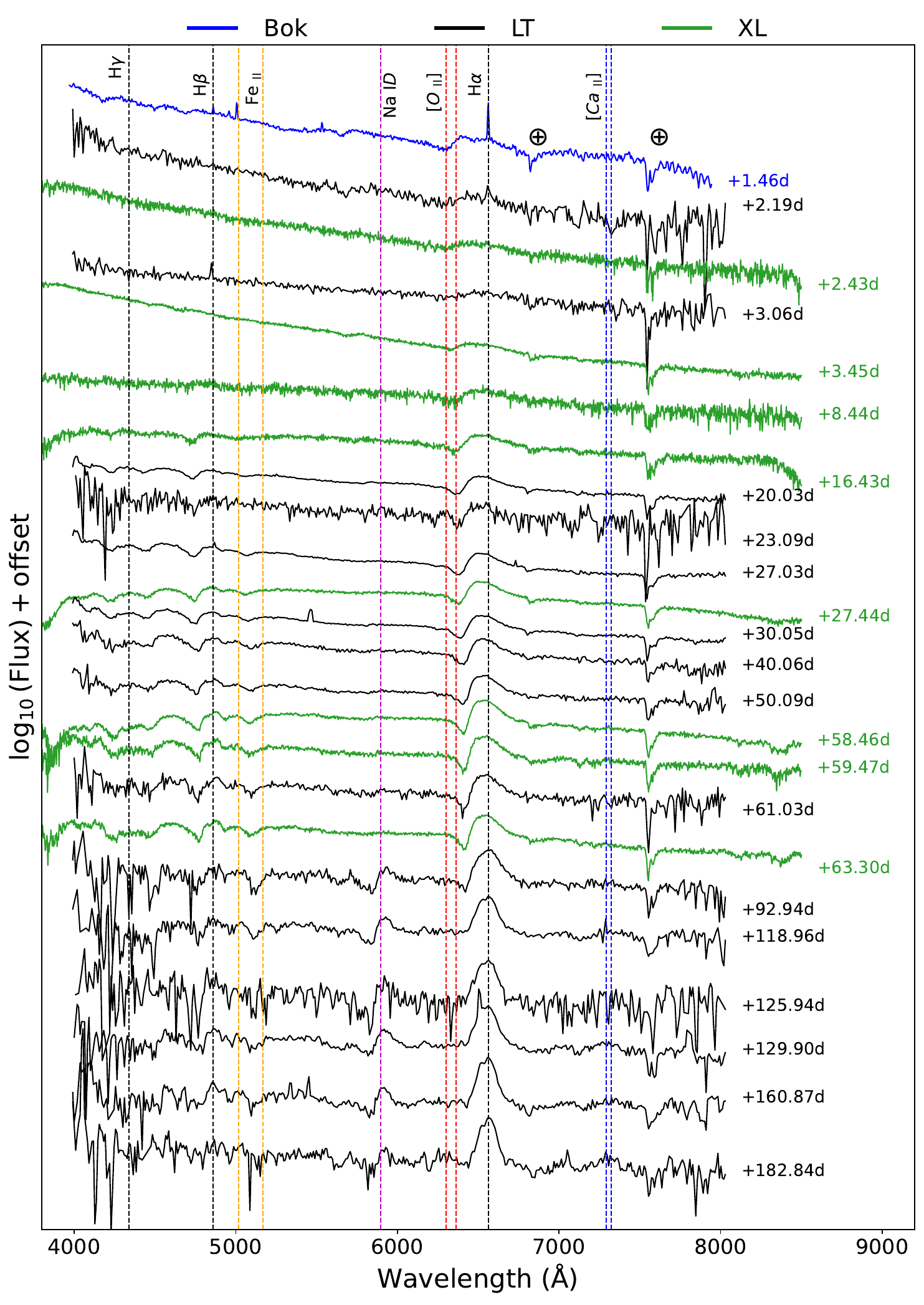}
\caption{Optical spectral sequence of SN~2025gvs. Prominent spectral features are indicated by coloured markers, with the phases measured relative to the adopted explosion epoch. The spectra have been corrected for the redshift and scaled to the corresponding photometric measurements, while arbitrary vertical shifts are applied to facilitate comparison. Telluric absorption features are marked by encircled plus signs. Spectra obtained with different telescope and instrument combinations are distinguished by different colours. }
\label{fig:spec:spevo}
\end{center}
\end{figure}

Spectroscopic observations of SN~2025gvs were obtained from +1.4~d to +182.8~d relative to the explosion epoch, covering the evolution from the early post-explosion phase to the nebular regime. A summary of the observations is given in Table~\ref{tab:spec}, and the resulting spectral sequence is displayed in Fig.~\ref{fig:spec:spevo}, highlighting the evolution through the photospheric and early nebular phases.

The earliest spectrum of SN~2025gvs, obtained with the Bok telescope at $t=1.46$~d\footnote{The spectrum was retrieved from the Transient Name Server (TNS): \url{https://www.wis-tns.org/object/2025gvs}.}, exhibits several narrow emission lines, including H$\alpha$, H$\beta$, [\ion{O}{III}]~$\lambda\lambda4959,5007$, and the weaker [\ion{S}{II}]~$\lambda\lambda6717,6731$, which are attributed to the underlying host galaxy. Weak absorption features around 4500 and 5500~\AA\ are visible at $t=1.46$ and 2.19~d. Similar features in SN~2012aw were interpreted as possible \ion{N}{II} absorption or high-velocity components of H$\beta$ and \ion{He}{I} $\lambda$5876 \citep{Bose2013MNRAS.433.1871B}, although their identification in SN~2025gvs remains uncertain. These features may indicate the presence of ionised nitrogen or high-velocity material in the outer ejecta.
No characteristic flash-ionisation features from highly ionised species, such as \ion{He}{II}, \ion{C}{III}, \ion{N}{III}, and \ion{N}{V}, are detected \citep{Bruch2021ApJ...912...46B,Bruch2023ApJ...952..119B,Dubey2026ApJ...999...93D}, suggesting no clear evidence of strong CSM interaction at these early epochs, although weak interaction cannot be ruled out.

Four additional spectra were obtained between $t\sim2$ and 4~d. At $t=2.43$ and $3.06$~d, the spectra remain largely featureless, showing only a weak, broad H$\alpha$ emission component barely distinguishable from the continuum. By $t=3.45$~d, the H$\alpha$ emission becomes more prominent, exhibiting a pronounced blueshift, while other spectral features remain weak or undetectable \citep{Anderson2014,Peng2026A&A...705A.104P}.
Beyond $t=8$~d, broad H$\alpha$ emission dominates the observed spectra. The progressive evolution of the line profile is accompanied by a reduction in the velocity offset, bringing the emission maximum increasingly close to the rest-frame wavelength of $6563$~\AA. At the end of the photospheric phase, the H$\alpha$ peak is expected to lie near the zero-velocity position \citep{Anderson2014bMNRAS.441..671A}. Further details of the line evolution are given in Sect.~\ref{Line}.

As the ejecta of SN~2025gvs evolves, the spectral features gradually become richer. By $t=16.43$~d, H$\beta$ and H$\gamma$ become identifiable, while metal lines emerge progressively. By around $t=30$~d, Fe~II~$\lambda\lambda5018,5169$ become prominent features.
These features remain visible throughout the photospheric phase. By around $t=120$~d, the absorption component of the H$\alpha$ P-Cygni profile in SN~2025gvs has disappeared, while a strong emission component persists, marking the transition towards the nebular phase.
The Na~I~D doublet at $\lambda\lambda5890,5896$~\AA\ is first detected in SN~2025gvs at $t=92.94$~d and becomes increasingly prominent at later epochs. At the latest epoch of $t=182.84$~d, the spectrum of SN~2025gvs does not clearly show several forbidden transitions commonly expected in a fully optically thin nebular spectrum, including [O~I]~$\lambda\lambda6300,6364$~\AA, [Ca~II]~$\lambda\lambda7291,7324$~\AA, and Mg~I]~$\lambda4571$~\AA. 
The absence or weakness of these features may indicate that the ejecta of SN~2025gvs had not yet become fully optically thin at this epoch, as also suggested by the flattening of the light curve from $t\sim150$ d (see Fig.~\ref{fig:Lbol}). Alternatively, the low signal-to-noise ratio of the spectrum may have prevented their detection.

\subsection{Line velocity} 
\label{Line}
\begin{table}[htbp]
\centering
\caption{Velocity measurements of the main absorption minima (in km s$^-1$), with the corresponding uncertainties given in parentheses.}
\label{tab:linev}
\begin{tabular}{c c c c}
\hline\hline
Phase$^a$ & H$\alpha$    & H$\beta$ & Fe II $\lambda5169$ \\
\text{[days]}    & \text{[km s$^{-1}$]} & \text{[km s$^{-1}$]} & \text{[km s$^{-1}$]}  \\
\hline
+3.45 &11520(360)   & -- &  -- \\
+8.44 & 10740(300)   & -- &  -- \\
+16.43 & 10270(220)   & 8531(320) &  -- \\
+20.03 & 8550(200)    & 8400(220) &  -- \\
+23.09 & 8420(680)    & -- &  -- \\
+27.03 & 8180(210)    & 7930(280) &  -- \\
+27.44 & 8170(240)   &  7720(300) &  6840(200) \\
+30.05 & 7580(360)   &  7470 (260) &  7100(380) \\
+40.06& 7020(210)   &  6490 (370) &  7170(460) \\
+50.09 &7500(180)   &  7260 (320) &  6500(500) \\
+58.46 &7070 (230)   &  6470(360)  &  4650(280) \\
+61.03 &6750 (240)   &  7190 (340)  &  4850(500) \\
+63.30 &6690 (260)   &  6310 (360)  &  4460(300)\\
+92.94 & 6350 (380)   &  --  &  --\\

\hline
\end{tabular}
\begin{flushleft}
    $^a$ Phases are calculated relative to the explosion epoch (MJD = 60770.0) in the reference frame of the observer. 
    \end{flushleft}
\end{table}

\begin{figure}[htbp]
\centering
\includegraphics[width=1.0\linewidth]{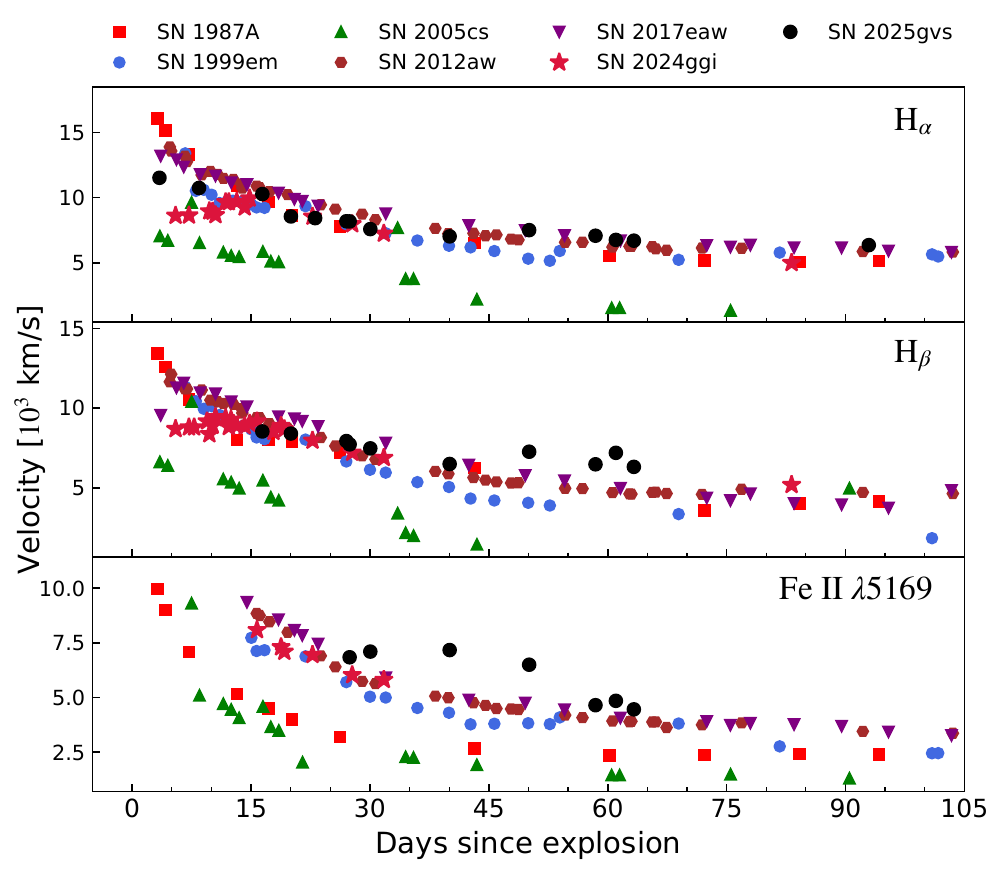}
\caption{Comparison of the H$\alpha$, H$\beta$, and \ion{Fe}{II}~$\lambda5169$ velocity evolution of SN~2025gvs with other Type~II SNe. Symbols identify individual SNe as indicated in the legend. Measurements and uncertainties for SN~2025gvs are listed in Table~\ref{tab:linev}.}
\label{fig:spec_velocity}
\end{figure}

Reliable absorption velocities can be measured only for H$\alpha$, H$\beta$, and \ion{Fe}{II}~$\lambda5169$ in the spectral sequence of SN~2025gvs, owing to the limited number of well-defined P-Cygni absorption features. The velocities were determined from the wavelength shifts corresponding to the minima of the absorption features, while the associated uncertainties were estimated using Markov chain Monte Carlo  sampling. The measured line velocities of SN~2025gvs are reported in Table~\ref{tab:linev}, and their temporal evolution is compared with that of other SNe in Fig.~\ref{fig:spec_velocity}.

As shown in Table~\ref{tab:linev}, the H$\alpha$ velocities of SN~2025gvs are generally higher than those measured from H$\beta$ and \ion{Fe}{II}~$\lambda5169$, consistent with H$\alpha$ forming in the outer H-rich ejecta and the other lines probing relatively deeper layers. The \ion{Fe}{II}~$\lambda5169$ velocity is commonly used as a proxy for the photospheric velocity in Type~II SNe \citep{Schmutz1990ApJ...355..255S, Dessart2005AA, 2026A&A...709A.156P, 2026A&A...706A.271Z}. 
The H$\alpha$ velocities of SN~2025gvs are comparable to those of SNe~1999em, 2012aw, and 2017eaw, but generally higher than those of SN~2005cs (see Fig.~\ref{fig:spec_velocity}).
The H$\beta$ velocities also remain broadly comparable to those of normal events, although they exhibit relatively flat evolution at intermediate phases and lie towards the upper end of the comparison sample. A more pronounced flattening occurs in \ion{Fe}{II}~$\lambda5169$, with velocities remaining near 7000~km~s$^{-1}$ at $\sim30$--50~d, above those of the comparison objects, before declining to approximately 4500~km~s$^{-1}$ around day 60 and approaching the values of SNe~2012aw and 2017eaw. This behaviour may reflect a temporarily slower recession of the effective line-forming region towards lower-velocity ejecta. Differences in the ejecta density structure and the evolution of ionisation and line optical depth could maintain appreciable \ion{Fe}{II} absorption at higher velocities, producing the elevated and relatively flat velocity evolution. The subsequent decline would then be consistent with the line-forming region moving into deeper, slower-moving layers.

\subsection{Comparison of Type II SNe spectra}
\label{Spectra}

\begin{figure}[!htbp]
    \centering
    \includegraphics[width=1.0\linewidth]{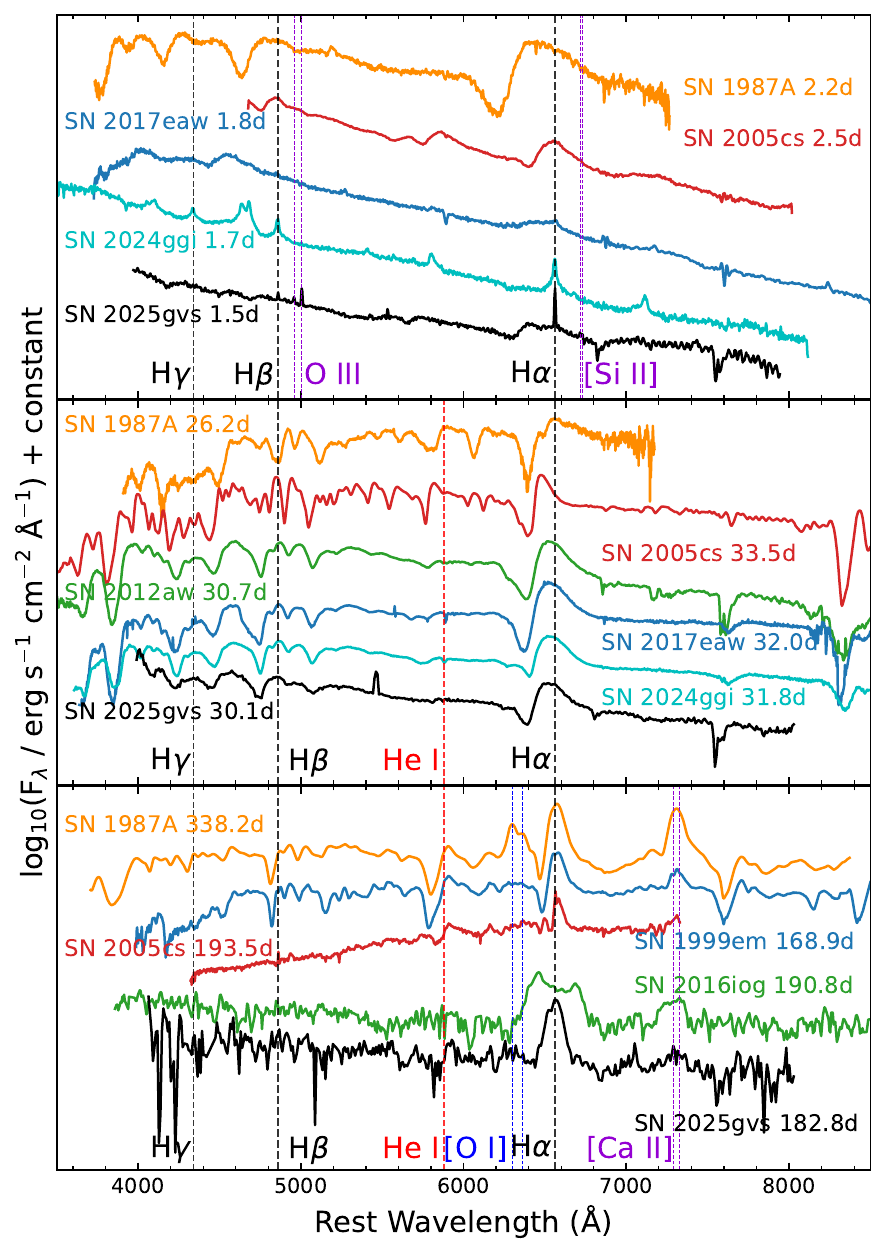} 
    \caption{Spectral comparison of SN~2025gvs with other Type~II SNe during the early (top), plateau (middle), and nebular (bottom) phases. All spectra are shown in the rest frame and corrected for reddening.}
    \label{fig:com-spec}
\end{figure}

To compare the spectral evolution of SN~2025gvs with that of other Type~II SNe, we present spectral comparisons covering the early photospheric, recombination, and nebular phases in Fig.~\ref{fig:com-spec}\footnote{Spectra of the comparison objects were obtained from the WISeRep database \citep[\url{https://www.wiserep.org/},][]{Yaron2012PASP..124..668Y,Goldwasser2022TNSAN.191....1G}.}. 
The upper panel of Fig.~\ref{fig:com-spec} compares the earliest spectrum of SN~2025gvs at $t=1.5$~d with those of SNe~1987A, 2005cs, 2017eaw, and 2024ggi at comparable phases. While SNe~2017eaw and 2024ggi exhibit flash-ionisation features of varying strengths, SN~2025gvs shows no detectable high-ionisation features, with the narrow emission lines attributed to the host galaxy. The underlying spectrum of SN~2025gvs therefore more closely resembles that of SN~2005cs. However, SN~2005cs is a low-luminosity Type~IIP SN characterised by lower ejecta expansion velocities than SN~2025gvs, indicating that the spectral resemblance does not extend to the ejecta kinematics.

The middle panel of Fig.~\ref{fig:com-spec} compares the recombination-phase spectrum of SN~2025gvs at $t=30.1$~d with those of SNe~1987A, 2005cs, 2012aw, 2017eaw, and 2024ggi at comparable phases. The H$\alpha$ profile of SN~2025gvs exhibits a weak absorption component and a blueshifted emission peak, as discussed in Sect.~\ref{Line} \citep{Anderson2014}. Following \citet{Guti2014ApJ...786L..15G}, we quantify the relative strengths of the H$\alpha$ absorption and emission components using the equivalent-width ratio $a/e$. SN~2025gvs has a low ratio of $a/e=0.16$, compared with $0.65$, $0.64$, $0.45$, $0.30$, and $0.16$ for SNe~1987A, 2005cs, 2012aw, 2017eaw, and 2024ggi, respectively. Such weak absorption may arise from a relatively low H-rich envelope mass or a steep density gradient in the ejecta, which could reduce the absorbing column density. Alternatively, additional H$\alpha$ emission from ejecta--CSM interaction could partially fill the absorption trough. However, the absence of clear early CSM interaction signatures suggests that the ejecta structure may play a more important role, although a weak interaction contribution cannot be excluded. In addition, SN~2025gvs exhibits weaker metal lines than the comparison SNe at similar phases, potentially reflecting a higher photospheric temperature, a lower line-forming density, or differences in the ionisation and excitation conditions \citep{Luc2013MNRAS.433.1745D}. These spectral characteristics suggest differences in the physical conditions and density structure of the ejecta compared with those of typical Type~II SNe.

Due to observational constraints, the final spectrum obtained for SN~2025gvs was acquired at $t=182.8$~d. At this epoch, its spectral appearance differs substantially from those of SNe~1987A and 1999em at comparable nebular phases. Both SNe~1987A and 1999em exhibit prominent metal emission features in addition to H lines, while their H$\alpha$ profiles retain noticeable absorption components. In contrast, SN~2025gvs shows a spectrum dominated by H$\alpha$, with the absorption component largely absent and no other strong metal features clearly identified. Its spectral appearance is more reminiscent of SN~2005cs, which likewise shows a weak or absent H$\alpha$ absorption component and relatively weak He~I~$\lambda5878$ emission, and shares some similarities with SN~2016iog. Nevertheless, unlike a fully optically thin nebular spectrum, the $t=182.8$~d spectrum of SN~2025gvs does not show clear [Ca~II]~$\lambda\lambda7291,7324$ or other prominent forbidden-line emission. This may indicate that the ejecta had not yet become fully optically thin, although the relatively low signal-to-noise ratio of the spectrum could also prevent the detection of weak emission features.

\section{Summary and discussion}
\label{section:sum}

We present a comprehensive investigation of the photometric and spectroscopic evolution of SN~2025gvs, with particular emphasis on its light-curve properties and the constraints on the progenitor and circumstellar environment. Based on the available observations, we model both the bolometric light curve and the multi-band photometric evolution using independent approaches. The principal results are summarised as follows:
\begin{itemize}
\item SN~2025gvs reaches peak absolute magnitudes of $M_o=-17.40\pm0.02$~mag and $M_R=-17.59\pm0.03$~mag, respectively, placing it within the luminosity range of normal Type~IIP SNe. However, its plateau duration of approximately 72~d is relatively short compared with the typical duration of $\sim100$~d. More notably, SN~2025gvs exhibits a distinctive two-stage rise in most of the redder optical bands. The $o$-band light curve initially rises rapidly for approximately 6.5~d, followed by a much slower but sustained brightening over several tens of days, reaching maximum light at $t\sim38$~d. This behaviour differs from the relatively flat plateaus typically observed in Type~IIP SNe. 

\item 
Under the adopted single-star evolutionary assumptions, modelling of the bolometric light curve with the semi-analytical LC2 model and of the multiband photometry with the Redback Type~II surrogate model both favour a relatively low-mass progenitor for SN~2025gvs. In particular, the surrogate model suggests an RSG progenitor with an initial mass of approximately $11~M_{\odot}$, although this estimate remains model-dependent. The LC2 model yields a kinetic energy of $E_{\rm k}=2.39^{+0.56}_{-0.26}\times10^{51}$~erg, while the surrogate model gives an explosion energy of $E_{\rm sn}=1.86^{+0.02}_{-0.02}\times10^{51}$~erg, both suggesting a relatively energetic explosion compared with typical Type~IIP SNe. Furthermore, the late-time luminosity yields an estimated $^{56}$Ni mass of $M(^{56}\mathrm{Ni})=0.046\pm0.010\,M_{\odot}$, although possible additional luminosity contributions introduce systematic uncertainties.

\item The spectral evolution of SN~2025gvs broadly resembles that of typical Type~IIP SNe, but exhibits several notable differences. In particular, SN~2025gvs shows a significantly weaker H$\alpha$ absorption component and generally weaker metal lines than the comparison SNe at similar phases.  The weak H$\alpha$ absorption may reflect a lower H-rich envelope mass or differences in the ejecta density structure, while the weaker metal lines could be associated with differences in the temperature, density, or ionisation conditions of the line-forming regions. 

\end{itemize}

The relatively short plateau of SN~2025gvs may indicate a reduced H-rich envelope mass at the time of explosion, although the plateau duration also depends on the explosion energy and progenitor radius. While our light-curve modelling favours a relatively low-mass RSG progenitor under the adopted single-star evolutionary assumptions, a binary origin cannot be excluded. Binary mass transfer and common-envelope evolution can substantially alter the final stellar structure and reduce the H-rich envelope mass, potentially producing a shorter plateau \citep{Zapartas2019A&A...631A...5Z}. A particularly relevant example is the short-plateau Type~IIP SN~2018gj, for which \citet{Niu2026arXiv260106577N} identified an RSG progenitor in an unusually old stellar environment, inconsistent with the evolutionary timescale expected for a single star with comparable progenitor properties. Binary evolution simulations suggest that mass transfer followed by a close-binary merger can explain both the extended evolutionary timescale and the modified H-rich envelope structure. Similarly, binary interaction could have altered the envelope structure of SN~2025gvs without producing an obviously unusual RSG progenitor. Furthermore, the subsolar metallicity of the host galaxy may reduce the efficiency of metallicity-dependent stellar winds, making binary-driven mass loss a plausible alternative. However, unlike SN~2018gj, SN~2025gvs lacks both a direct progenitor identification and sufficiently resolved stellar population data to constrain its evolutionary age. Consequently, the available observations cannot conclusively distinguish between single-star and binary evolutionary pathways.

\section{Data availability}
\label{Data}
Optical photometric measurements of SN 2025gvs are available at the CDS via https://cdsarc.cds.unistra.fr/viz-bin/cat/J/A+A/xxx/xxx. 
Our observations of the spectra are available via the Weizmann Interactive SN Data Repository (WISeREP; \citealt{Yaron2012PASP..124..668Y}).

\bibliographystyle{aa}
\bibliography{ref2p} 

\begin{thebibliography}{104}
\expandafter\ifx\csname natexlab\endcsname\relax\def\natexlab#1{#1}\fi

\bibitem[{{Anderson} {et~al.}(2014{\natexlab{a}}){Anderson}, {Dessart}, {Gutierrez}, {Hamuy}, {Morrell}, {Phillips}, {Folatelli}, {Stritzinger}, {Freedman}, {Gonz{\'a}lez-Gait{\'a}n}, {McCarthy}, {Suntzeff}, \& {Thomas-Osip}}]{Anderson2014bMNRAS.441..671A}
{Anderson}, J.~P., {Dessart}, L., {Gutierrez}, C.~P., {et~al.} 2014{\natexlab{a}}, \mnras, 441, 671

\bibitem[{{Anderson} {et~al.}(2014{\natexlab{b}}){Anderson}, {Gonz{\'a}lez-Gait{\'a}n}, {Hamuy}, {Guti{\'e}rrez}, {Stritzinger}, {Olivares E.}, {Phillips}, {Schulze}, {Antezana}, {Bolt}, {Campillay}, {Castell{\'o}n}, {Contreras}, {de Jaeger}, {Folatelli}, {F{\"o}rster}, {Freedman}, {Gonz{\'a}lez}, {Hsiao}, {Krzemi{\'n}ski}, {Krisciunas}, {Maza}, {McCarthy}, {Morrell}, {Persson}, {Roth}, {Salgado}, {Suntzeff}, \& {Thomas-Osip}}]{Anderson2014}
{Anderson}, J.~P., {Gonz{\'a}lez-Gait{\'a}n}, S., {Hamuy}, M., {et~al.} 2014{\natexlab{b}}, \apj, 786, 67

\bibitem[{{Andrews} \& {Smith}(2018)}]{Andrews2018MNRAS.477...74A}
{Andrews}, J.~E. \& {Smith}, N. 2018, \mnras, 477, 74

\bibitem[{Arnett(1996)}]{Arnett1996SupernovaeAN}
Arnett, D.~C. 1996, in Supernovae and Nucleosynthesis

\bibitem[{{Barbon} {et~al.}(1979){Barbon}, {Ciatti}, \& {Rosino}}]{Levesque1979A&A....72..287B}
{Barbon}, R., {Ciatti}, F., \& {Rosino}, L. 1979, \aap, 72, 287

\bibitem[{{Becker}(2015)}]{Becker2015ascl}
{Becker}, A. 2015, {HOTPANTS: High Order Transform of PSF ANd Template Subtraction}, Astrophysics Source Code Library

\bibitem[{{Bertin}(2010)}]{Bertin2010ascl.soft10063B}
{Bertin}, E. 2010, {SCAMP: Automatic Astrometric and Photometric Calibration}, Astrophysics Source Code Library, record ascl:1010.063

\bibitem[{{Blinnikov} {et~al.}(2000){Blinnikov}, {Lundqvist}, {Bartunov}, {Nomoto}, \& {Iwamoto}}]{Blinnikov2000ApJ...532.1132B}
{Blinnikov}, S., {Lundqvist}, P., {Bartunov}, O., {Nomoto}, K., \& {Iwamoto}, K. 2000, \apj, 532, 1132

\bibitem[{{Blinnikov} \& {Bartunov}(1993)}]{Blinnikov1993A&A...273..106B}
{Blinnikov}, S.~I. \& {Bartunov}, O.~S. 1993, \aap, 273, 106

\bibitem[{{Blinnikov} {et~al.}(2006){Blinnikov}, {R{\"o}pke}, {Sorokina}, {Gieseler}, {Reinecke}, {Travaglio}, {Hillebrandt}, \& {Stritzinger}}]{Blinnikov2006A&A...453..229B}
{Blinnikov}, S.~I., {R{\"o}pke}, F.~K., {Sorokina}, E.~I., {et~al.} 2006, \aap, 453, 229

\bibitem[{{Bose} {et~al.}(2013){Bose}, {Kumar}, {Sutaria}, {Kumar}, {Roy}, {Bhatt}, {Pandey}, {Chandola}, {Sagar}, {Misra}, \& et~al.}]{Bose2013MNRAS.433.1871B}
{Bose}, S., {Kumar}, B., {Sutaria}, F., {et~al.} 2013, \mnras, 433, 1871

\bibitem[{Bradley {et~al.}(2025)Bradley, Sip{\H o}cz, Robitaille, Tollerud, Vin{\'{\i}}cius, Deil, Barbary, Wilson, Busko, Donath, G{\"u}nther, Cara, Lim, Me{\ss}linger, Burnett, Conseil, Droettboom, Bostroem, Bray, Bratholm, Jamieson, Ginsburg, Barentsen, Craig, Pascual, Rathi, Perrin, \& Morris}]{Photoutils_Bradley202514889440}
Bradley, L., Sip{\H o}cz, B., Robitaille, T., {et~al.} 2025, astropy/photutils: 2.2.0

\bibitem[{{Brennan} \& {Fraser}(2022)}]{Brennan2022A&A...667A..62B}
{Brennan}, S.~J. \& {Fraser}, M. 2022, \aap, 667, A62

\bibitem[{{Bruch} {et~al.}(2021){Bruch}, {Gal-Yam}, {Schulze}, {Yaron}, {Yang}, {Soumagnac}, {Rigault}, {Strotjohann}, {Ofek}, {Sollerman}, {Masci}, {Barbarino}, {Ho}, {Fremling}, {Perley}, {Nordin}, {Cenko}, {Adams}, {Adreoni}, {Bellm}, {Blagorodnova}, {Bulla}, {Burdge}, {De}, {Dhawan}, {Drake}, {Duev}, {Dugas}, {Graham}, {Graham}, {Irani}, {Jencson}, {Karamehmetoglu}, {Kasliwal}, {Kim}, {Kulkarni}, {Kupfer}, {Liang}, {Mahabal}, {Miller}, {Prince}, {Riddle}, {Sharma}, {Smith}, {Taddia}, {Taggart}, {Walters}, \& {Yan}}]{Bruch2021ApJ...912...46B}
{Bruch}, R.~J., {Gal-Yam}, A., {Schulze}, S., {et~al.} 2021, \apj, 912, 46

\bibitem[{{Bruch} {et~al.}(2023){Bruch}, {Gal-Yam}, {Yaron}, {Chen}, {Strotjohann}, {Irani}, {Zimmerman}, {Schulze}, {Yang}, {Kim}, {Bulla}, {Sollerman}, {Rigault}, {Ofek}, {Soumagnac}, {Masci}, {Fremling}, {Perley}, {Nordin}, {Cenko}, {Ho}, {Adams}, {Adreoni}, {Bellm}, {Blagorodnova}, {Burdge}, {De}, {Dekany}, {Dhawan}, {Drake}, {Duev}, {Graham}, {Graham}, {Jencson}, {Karamehmetoglu}, {Kasliwal}, {Kulkarni}, {Miller}, {Neill}, {Prince}, {Riddle}, {Rusholme}, {Sharma}, {Smith}, {Sravan}, {Taggart}, {Walters}, \& {Yan}}]{Bruch2023ApJ...952..119B}
{Bruch}, R.~J., {Gal-Yam}, A., {Yaron}, O., {et~al.} 2023, \apj, 952, 119

\bibitem[{{Buta} \& {Keel}(2019)}]{Buta2019MNRAS.487..832B}
{Buta}, R.~J. \& {Keel}, W.~C. 2019, \mnras, 487, 832

\bibitem[{{Catchpole} {et~al.}(1988){Catchpole}, {Whitelock}, {Feast}, {Menzies}, {Glass}, {Marang}, {Laing}, {Spencer Jones}, {Roberts}, {Balona}, {Carter}, {Laney}, {Evans}, {Sekiguchi}, {Hutchinson}, {Maddison}, {Albinson}, {Evans}, {Allen}, {Winkler}, {Fairall}, {Corbally}, {Davies}, \& {Parker}}]{Catchpole1988MNRAS.231P..75C}
{Catchpole}, R.~M., {Whitelock}, P.~A., {Feast}, M.~W., {et~al.} 1988, \mnras, 231, 75P

\bibitem[{{Catchpole} {et~al.}(1989){Catchpole}, {Whitelock}, {Menzies}, {Feast}, {Marang}, {Sekiguchi}, {van Wyk}, {Roberts}, {Balona}, {Egan}, {Carter}, {Laney}, {Laing}, {Spencer Jones}, {Glass}, {Winkler}, {Fairall}, {Lloyd Evans}, {Cropper}, {Shenton}, {Hill}, {Payne}, {Jones}, {Wargau}, {Mason}, {Jeffery}, {Hellier}, {Parker}, {Chini}, {James}, {Doyle}, {Butler}, \& {Bromage}}]{Catchpole1989MNRAS.237P..55C}
{Catchpole}, R.~M., {Whitelock}, P.~A., {Menzies}, J.~W., {et~al.} 1989, \mnras, 237, 55P

\bibitem[{{Chen} {et~al.}(2024){Chen}, {Kumar}, {Er}, {Guo}, {Yang}, {Lin}, {Fang}, {Du}, {Liu}, {Zhao}, \& et~al.}]{2024ApJ...971L...2C}
{Chen}, X., {Kumar}, B., {Er}, X., {et~al.} 2024, \apjl, 971, L2

\bibitem[{{Chen} {et~al.}(2026){Chen}, {Sun}, {Xi}, {Chen}, {Zhang}, {Niu}, {Jin}, {Mao}, {Wang}, {Tinyanont}, {Chanchaiworawit}, {Noysena}, {Aguado}, {Perez-Fournon}, {Poidevin}, {Maund}, {Chen}, {Du}, {L{\'o}pez Fern{\'a}ndez-Nespral}, {Fang}, {Gao}, {Guo}, {He}, {Hong}, {Hou}, {Li}, {Li}, {Liu}, {L{\'o}pez-Oramas}, {Mu}, {Rojas-Bravo}, {Tian}, {Wang}, {Wang}, {Wang}, {Wang}, {Wang}, {Wiersema}, {Wu}, {Zhen}, {Zheng}, {Zhu}, {Zhu}, {Fan}, {Li}, {Wu}, \& {Liu}}]{Chen2026arXiv260204309C}
{Chen}, X., {Sun}, N.-C., {Xi}, Q., {et~al.} 2026, arXiv e-prints, arXiv:2602.04309

\bibitem[{{Conroy} \& {Gunn}(2010)}]{Conroy2010ApJ...712..833C}
{Conroy}, C. \& {Gunn}, J.~E. 2010, \apj, 712, 833

\bibitem[{{Conroy} {et~al.}(2009){Conroy}, {Gunn}, \& {White}}]{Conroy2009ApJ...699..486C}
{Conroy}, C., {Gunn}, J.~E., \& {White}, M. 2009, \apj, 699, 486

\bibitem[{{Das} {et~al.}(2025){Das}, {Kasliwal}, {Fremling}, {Sollerman}, {Perley}, {De}, {Tzanidakis}, {Sit}, {Adams}, {Anand}, {Ahumuda}, {Andreoni}, {Brennan}, {Brink}, {Bruch}, {Chen}, {Chu}, {Cook}, {Covarrubias}, {Dahiwale}, {Earley}, {Ho}, {Gal-Yam}, {Gangopadhyay}, {Hammerstein}, {Hinds}, {Karambelkar}, {Kong}, {Kulkarni}, {Jegou du Laz}, {Liu}, {Meynardie}, {Miller}, {Nir}, {Patra}, {Pessi}, {Rich}, {Rehemtulla}, {Rose}, {Rusholme}, {Schulze}, {Sharma}, {Singh}, {Smith}, {Stein}, {Mandigo-Stoba}, {Strotjohann}, {Qin}, {Wise}, {Wold}, {Yan}, {Yang}, {Yao}, \& {Zimmerman}}]{Das2025PASP..137d4203D}
{Das}, K.~K., {Kasliwal}, M.~M., {Fremling}, C., {et~al.} 2025, \pasp, 137, 044203

\bibitem[{{Das} {et~al.}(2026){Das}, {Kasliwal}, {Sollerman}, {Fremling}, {Moriya}, {Hinds}, {Perley}, {Bellm}, {Chen}, {O'Connor}, {Coughlin}, {Jacobson-Gal{\'a}n}, {Gangopadhyay}, {Graham}, {Kulkarni}, {Purdum}, {Sarin}, {Schulze}, {Singh}, {Tsuna}, \& {Wold}}]{2026PASP..138b4204D}
{Das}, K.~K., {Kasliwal}, M.~M., {Sollerman}, J., {et~al.} 2026, \pasp, 138, 024204

\bibitem[{{de Jaeger} {et~al.}(2018){de Jaeger}, {Anderson}, {Galbany}, {Gonz{\'a}lez-Gait{\'a}n}, {Hamuy}, {Phillips}, {Stritzinger}, {Contreras}, {Folatelli}, {Guti{\'e}rrez}, {Hsiao}, {Morrell}, {Suntzeff}, {Dessart}, \& {Filippenko}}]{2018MNRAS.476.4592D}
{de Jaeger}, T., {Anderson}, J.~P., {Galbany}, L., {et~al.} 2018, \mnras, 476, 4592

\bibitem[{{Dessart} \& {Hillier}(2005)}]{Dessart2005AA}
{Dessart}, L. \& {Hillier}, D.~J. 2005, \aap, 437, 667

\bibitem[{{Dessart} \& {Hillier}(2008)}]{2008MNRAS.383...57D}
{Dessart}, L. \& {Hillier}, D.~J. 2008, \mnras, 383, 57

\bibitem[{{Dessart} \& {Hillier}(2011)}]{2011MNRAS.410.1739D}
{Dessart}, L. \& {Hillier}, D.~J. 2011, \mnras, 410, 1739

\bibitem[{{Dessart} {et~al.}(2013){Dessart}, {Hillier}, {Waldman}, \& {Livne}}]{Luc2013MNRAS.433.1745D}
{Dessart}, L., {Hillier}, D.~J., {Waldman}, R., \& {Livne}, E. 2013, \mnras, 433, 1745

\bibitem[{{Dubey} {et~al.}(2026){Dubey}, {Misra}, {Cs{\"o}rnyei}, {Dastidar}, {Howell}, {Sand}, {Valenti}, {Zheng}, {Filippenko}, {Jha}, {Sollerman}, {Brown}, {Alexander}, {Andrews}, {Andrews}, {Betz}, {Born}, {Bostow}, {Bostroem}, {Brennan}, {Brink}, {Christy}, {Chuang}, {Dong}, {Dukiya}, {Farah}, {Franz}, {Padilla Gonzalez}, {Haislip}, {Hoang}, {Hosseinzadeh}, {Hsu}, {Jennings}, {Kouprianov}, {Lundquist}, {Macrie}, {McCully}, {Mchaty}, {Mehta}, {Mora}, {Newsome}, {Pearson}, {Pichay}, {Ransome}, {Ravi}, {Reichart}, {Meza Retamal}, {Risin}, {Shrestha}, {Singh}, {Smith}, {Subrayan}, {Terreran}, \& {Wu}}]{Dubey2026ApJ...999...93D}
{Dubey}, M., {Misra}, K., {Cs{\"o}rnyei}, G., {et~al.} 2026, \apj, 999, 93

\bibitem[{{Elmhamdi} {et~al.}(2003){Elmhamdi}, {Danziger}, {Chugai}, {Pastorello}, {Turatto}, {Cappellaro}, {Altavilla}, {Benetti}, {Patat}, \& {Salvo}}]{Elmhamdi2002PhotometryAS}
{Elmhamdi}, A., {Danziger}, I.~J., {Chugai}, N., {et~al.} 2003, \mnras, 338, 939

\bibitem[{{Ertini} {et~al.}(2025){Ertini}, {Regna}, {Ferrari}, {Bersten}, {Folatelli}, {Mendez Llorca}, {Fern{\'a}ndez-Laj{\'u}s}, {Ferrero}, {Hueichap{\'a}n D{\'\i}az}, {Cartier}, {Rom{\'a}n Aguilar}, {Putkuri}, {Piccirilli}, {Cellone}, {Moreno}, {Orellana}, {Prieto}, {Gerlach}, {Acosta}, {Ritacco}, {Schujman}, \& {Vald{\'e}z}}]{Ertini2025A&A...699A..60E}
{Ertini}, K., {Regna}, T.~A., {Ferrari}, L., {et~al.} 2025, \aap, 699, A60

\bibitem[{{Fang} {et~al.}(2025{\natexlab{a}}){Fang}, {Maeda}, {Ye}, {Moriya}, \& {Matsumoto}}]{2025ApJ...978...35F}
{Fang}, Q., {Maeda}, K., {Ye}, H., {Moriya}, T.~J., \& {Matsumoto}, T. 2025{\natexlab{a}}, \apj, 978, 35

\bibitem[{{Fang} {et~al.}(2025{\natexlab{b}}){Fang}, {Moriya}, {Maeda}, {Dorozsmai}, \& {Silva-Farf{\'a}n}}]{2025ApJ...990...60F}
{Fang}, Q., {Moriya}, T.~J., {Maeda}, K., {Dorozsmai}, A., \& {Silva-Farf{\'a}n}, J. 2025{\natexlab{b}}, \apj, 990, 60

\bibitem[{{Faran} {et~al.}(2019){Faran}, {Goldfriend}, {Nakar}, \& {Sari}}]{Faran2019ApJ...879...20F}
{Faran}, T., {Goldfriend}, T., {Nakar}, E., \& {Sari}, R. 2019, \apj, 879, 20

\bibitem[{{Faran} {et~al.}(2014){Faran}, {Poznanski}, {Filippenko}, {Chornock}, {Foley}, {Ganeshalingam}, {Leonard}, {Li}, {Modjaz}, {Nakar}, {Serduke}, \& {Silverman}}]{Faran2014MNRAS.442..844F}
{Faran}, T., {Poznanski}, D., {Filippenko}, A.~V., {et~al.} 2014, \mnras, 442, 844

\bibitem[{{Filippenko}(1997)}]{Filippenko1997ARA&A..35..309F}
{Filippenko}, A.~V. 1997, \araa, 35, 309

\bibitem[{{Goldwasser} {et~al.}(2022){Goldwasser}, {Yaron}, {Sass}, {Irani}, {Gal-Yam}, \& {Howell}}]{Goldwasser2022TNSAN.191....1G}
{Goldwasser}, S., {Yaron}, O., {Sass}, A., {et~al.} 2022, Transient Name Server AstroNote, 191, 1

\bibitem[{{Guti{\'e}rrez} {et~al.}(2014){Guti{\'e}rrez}, {Anderson}, {Hamuy}, {Gonz{\'a}lez-Gait{\'a}n}, {Folatelli}, {Morrell}, {Stritzinger}, {Phillips}, {McCarthy}, {Suntzeff}, \& {Thomas-Osip}}]{Guti2014ApJ...786L..15G}
{Guti{\'e}rrez}, C.~P., {Anderson}, J.~P., {Hamuy}, M., {et~al.} 2014, \apjl, 786, L15

\bibitem[{{Hiramatsu} {et~al.}(2021){Hiramatsu}, {Howell}, {Moriya}, {Goldberg}, {Hosseinzadeh}, {Arcavi}, {Anderson}, {Guti{\'e}rrez}, {Burke}, {McCully}, \& et~al.}]{Hiramatsu2021ApJ...913...55H}
{Hiramatsu}, D., {Howell}, D.~A., {Moriya}, T.~J., {et~al.} 2021, \apj, 913, 55

\bibitem[{{Hong} {et~al.}(2024){Hong}, {Sun}, {Niu}, {Wu}, {Xi}, \& {Liu}}]{Hong2024ApJ...977L..50H}
{Hong}, X., {Sun}, N.-C., {Niu}, Z., {et~al.} 2024, \apjl, 977, L50

\bibitem[{{Jacobson-Gal{\'a}n} {et~al.}(2024){Jacobson-Gal{\'a}n}, {Davis}, {Kilpatrick}, {Dessart}, {Margutti}, {Chornock}, {Foley}, {Arunachalam}, {Auchettl}, {Bom}, {Cartier}, {Coulter}, {Dimitriadis}, {Dickinson}, {Drout}, {Gagliano}, {Gall}, {Garretson}, {Izzo}, {Jones}, {LeBaron}, {Miao}, {Milisavljevic}, {Pan}, {Rest}, {Rojas-Bravo}, {Santos}, {Sears}, {Subrayan}, {Taggart}, \& {Tinyanont}}]{Jacobson2024ApJ...972..177J}
{Jacobson-Gal{\'a}n}, W.~V., {Davis}, K.~W., {Kilpatrick}, C.~D., {et~al.} 2024, \apj, 972, 177

\bibitem[{{J{\"a}ger} {et~al.}(2020){J{\"a}ger}, {Vink{\'o}}, {B{\'\i}r{\'o}}, {Heged{\"u}s}, {Borkovits}, {J{\"a}ger}, {Nagy}, {Moln{\'a}r}, \& {Kriskovics}}]{2020MNRAS.496.3725J}
{J{\"a}ger}, Jr., Z., {Vink{\'o}}, J., {B{\'\i}r{\'o}}, B.~I., {et~al.} 2020, \mnras, 496, 3725

\bibitem[{{Johnson} {et~al.}(2021){Johnson}, {Leja}, {Conroy}, \& {Speagle}}]{Johnson2021ApJS..254...22J}
{Johnson}, B.~D., {Leja}, J., {Conroy}, C., \& {Speagle}, J.~S. 2021, \apjs, 254, 22

\bibitem[{{Kasen} \& {Woosley}(2009)}]{Kasen2009ApJ...703.2205K}
{Kasen}, D. \& {Woosley}, S.~E. 2009, \apj, 703, 2205

\bibitem[{{Kilpatrick} {et~al.}(2023){Kilpatrick}, {Izzo}, {Bentley}, {Chambers}, {Coulter}, {Drout}, {de Boer}, {Foley}, {Gall}, {Halford}, \& et~al.}]{Kilpatrick2023MNRAS.524.2161K}
{Kilpatrick}, C.~D., {Izzo}, L., {Bentley}, R.~O., {et~al.} 2023, \mnras, 524, 2161

\bibitem[{{Kleiser} {et~al.}(2011){Kleiser}, {Poznanski}, {Kasen}, {Young}, {Chornock}, {Filippenko}, {Challis}, {Ganeshalingam}, {Kirshner}, {Li}, {Matheson}, {Nugent}, \& {Silverman}}]{Kleiser2011MNRAS.415..372K}
{Kleiser}, I. K.~W., {Poznanski}, D., {Kasen}, D., {et~al.} 2011, \mnras, 415, 372

\bibitem[{{Kozyreva} {et~al.}(2019){Kozyreva}, {Nakar}, \& {Waldman}}]{2019MNRAS.483.1211K}
{Kozyreva}, A., {Nakar}, E., \& {Waldman}, R. 2019, \mnras, 483, 1211

\bibitem[{{Lang} {et~al.}(2010){Lang}, {Hogg}, {Mierle}, {Blanton}, \& {Roweis}}]{Lang2010AJ....139.1782L}
{Lang}, D., {Hogg}, D.~W., {Mierle}, K., {Blanton}, M., \& {Roweis}, S. 2010, \aj, 139, 1782

\bibitem[{{Leonard} {et~al.}(2002){Leonard}, {Kanbur}, {Ngeow}, \& {Tanvir}}]{Leonard2002AAS...201.2303L}
{Leonard}, D.~C., {Kanbur}, S.~M., {Ngeow}, C.~C., \& {Tanvir}, N.~R. 2002, in American Astronomical Society Meeting Abstracts, Vol. 201, American Astronomical Society Meeting Abstracts, 23.03

\bibitem[{{Litvinova} \& {Nadezhin}(1983)}]{1983Ap&SS..89...89L}
{Litvinova}, I.~I. \& {Nadezhin}, D.~K. 1983, \apss, 89, 89

\bibitem[{{Litvinova} \& {Nadezhin}(1985)}]{1985SvAL...11..145L}
{Litvinova}, I.~Y. \& {Nadezhin}, D.~K. 1985, Soviet Astronomy Letters, 11, 145

\bibitem[{{Marino} {et~al.}(2013){Marino}, {Rosales-Ortega}, {S{\'a}nchez}, {Gil de Paz}, {V{\'\i}lchez}, {Miralles-Caballero}, {Kehrig}, {P{\'e}rez-Montero}, {Stanishev}, {Iglesias-P{\'a}ramo}, \& et~al.}]{2013A&A...559A.114M}
{Marino}, R.~A., {Rosales-Ortega}, F.~F., {S{\'a}nchez}, S.~F., {et~al.} 2013, \aap, 559, A114

\bibitem[{{Martinez} {et~al.}(2022{\natexlab{a}}){Martinez}, {Anderson}, {Bersten}, {Hamuy}, {Gonz{\'a}lez-Gait{\'a}n}, {Orellana}, {Stritzinger}, {Phillips}, {Guti{\'e}rrez}, {Burns}, \& et~al.}]{Martinez2022A&A...660A..42M}
{Martinez}, L., {Anderson}, J.~P., {Bersten}, M.~C., {et~al.} 2022{\natexlab{a}}, \aap, 660, A42

\bibitem[{{Martinez} \& {Bersten}(2019)}]{Martinez2019A&A...629A.124M}
{Martinez}, L. \& {Bersten}, M.~C. 2019, \aap, 629, A124

\bibitem[{{Martinez} {et~al.}(2022{\natexlab{b}}){Martinez}, {Bersten}, {Anderson}, {Hamuy}, {Gonz{\'a}lez-Gait{\'a}n}, {Stritzinger}, {Phillips}, {Guti{\'e}rrez}, {Burns}, {Contreras}, {de Jaeger}, {Ertini}, {Folatelli}, {F{\"o}rster}, {Galbany}, {Hoeflich}, {Hsiao}, {Morrell}, {Orellana}, {Pessi}, \& {Suntzeff}}]{Martinez_2022}
{Martinez}, L., {Bersten}, M.~C., {Anderson}, J.~P., {et~al.} 2022{\natexlab{b}}, \aap, 660, A40

\bibitem[{{Maund} \& {Smartt}(2009)}]{Maund2009Sci...324..486M}
{Maund}, J.~R. \& {Smartt}, S.~J. 2009, Science, 324, 486

\bibitem[{{Moriya} {et~al.}(2013){Moriya}, {Maeda}, {Taddia}, {Sollerman}, {Blinnikov}, \& {Sorokina}}]{Moriya2013MNRAS.435.1520M}
{Moriya}, T.~J., {Maeda}, K., {Taddia}, F., {et~al.} 2013, \mnras, 435, 1520

\bibitem[{{Moriya} {et~al.}(2023){Moriya}, {Subrayan}, {Milisavljevic}, \& {Blinnikov}}]{Moriya2023PASJ...75..634M}
{Moriya}, T.~J., {Subrayan}, B.~M., {Milisavljevic}, D., \& {Blinnikov}, S.~I. 2023, \pasj, 75, 634

\bibitem[{{Mould} {et~al.}(2000){Mould}, {Huchra}, {Freedman}, {Kennicutt}, {Ferrarese}, {Ford}, {Gibson}, {Graham}, {Hughes}, {Illingworth}, {Kelson}, {Macri}, {Madore}, {Sakai}, {Sebo}, {Silbermann}, \& {Stetson}}]{Mould2000ApJ...529..786M}
{Mould}, J.~R., {Huchra}, J.~P., {Freedman}, W.~L., {et~al.} 2000, \apj, 529, 786

\bibitem[{{Nadyozhin}(2003)}]{2003MNRAS.346...97N}
{Nadyozhin}, D.~K. 2003, \mnras, 346, 97

\bibitem[{{Nagy} {et~al.}(2014){Nagy}, {Ordasi}, {Vink{\'o}}, \& {Wheeler}}]{Nagy_2014}
{Nagy}, A.~P., {Ordasi}, A., {Vink{\'o}}, J., \& {Wheeler}, J.~C. 2014, \aap, 571, A77

\bibitem[{{Nicholl}(2018)}]{Nicholl_2018}
{Nicholl}, M. 2018, Research Notes of the American Astronomical Society, 2, 230

\bibitem[{{Niu} {et~al.}(2023){Niu}, {Sun}, {Maund}, {Zhang}, {Zhao}, \& {Liu}}]{Niu2023ApJ...955L..15N}
{Niu}, Z., {Sun}, N.-C., {Maund}, J.~R., {et~al.} 2023, \apjl, 955, L15

\bibitem[{{Niu} {et~al.}(2026){Niu}, {Sun}, {Zapartas}, {Souropanis}, {Cui}, {Maund}, {Andrews}, {Briel}, {Fraser}, {Gossage}, \& et~al.}]{Niu2026arXiv260106577N}
{Niu}, Z., {Sun}, N.-C., {Zapartas}, E., {et~al.} 2026, Science Bulletin, 71, 1023

\bibitem[{{Pastorello} {et~al.}(2009){Pastorello}, {Valenti}, {Zampieri}, {Navasardyan}, {Taubenberger}, {Smartt}, {Arkharov}, {B{\"a}rnbantner}, {Barwig}, {Benetti}, {Birtwhistle}, {Botticella}, {Cappellaro}, {Del Principe}, {di Mille}, {di Rico}, {Dolci}, {Elias-Rosa}, {Efimova}, {Fiedler}, {Harutyunyan}, {H{\"o}flich}, {Kloehr}, {Larionov}, {Lorenzi}, {Maund}, {Napoleone}, {Ragni}, {Richmond}, {Ries}, {Spiro}, {Temporin}, {Turatto}, \& {Wheeler}}]{Pastorello2009MNRAS.394.2266P}
{Pastorello}, A., {Valenti}, S., {Zampieri}, L., {et~al.} 2009, \mnras, 394, 2266

\bibitem[{{Patat} {et~al.}(1994){Patat}, {Barbon}, {Cappellaro}, \& {Turatto}}]{Patat1994A&A...282..731P}
{Patat}, F., {Barbon}, R., {Cappellaro}, E., \& {Turatto}, M. 1994, \aap, 282, 731

\bibitem[{{Peng} {et~al.}(2026{\natexlab{a}}){Peng}, {Benetti}, {Cai}, {Pastorello}, {Valerin}, {Reguitti}, {Fiore}, {Fang}, {Wang}, {Berton}, {Borsato}, {Cappellaro}, {Congiu}, {Elias-Rosa}, {Granata}, {Isern}, {La Mura}, {Ochner}, {Raddi}, {Terreran}, {Tomasella}, {Turatto}, {Yan}, {Pei}, {Wu}, {Zha}, {Wang}, {Wang}, \& {Pan}}]{Peng2026A&A...705A.104P}
{Peng}, Z.-H., {Benetti}, S., {Cai}, Y.-Z., {et~al.} 2026{\natexlab{a}}, \aap, 705, A104

\bibitem[{{Peng} {et~al.}(2026{\natexlab{b}}){Peng}, {Benetti}, {Cai}, {Pastorello}, {Zhao}, {Reguitti}, {Wang}, {Cappellaro}, {Elias-Rosa}, {Fang}, \& et~al.}]{2026A&A...709A.156P}
{Peng}, Z.-H., {Benetti}, S., {Cai}, Y.-Z., {et~al.} 2026{\natexlab{b}}, \aap, 709, A156

\bibitem[{{Popov}(1993)}]{1993ApJ...414..712P}
{Popov}, D.~V. 1993, \apj, 414, 712

\bibitem[{Ruz-Mieres {et~al.}(2025)Ruz-Mieres, zuzannakr, \& Angeli}]{GAIAXPY_Daniela202517943031}
Ruz-Mieres, D., zuzannakr, \& Angeli, F.~D. 2025, gaia-dpci/GaiaXPy: GaiaXPy v2.1.4

\bibitem[{{Sand} {et~al.}(2025){Sand}, {Pearson}, {Knierman}, {Jha}, {Lundquist}, {Andrews}, {Hoang}, {Shrestha}, {Dong}, {Janzen}, {Hosseinzadeh}, {Meza}, {Bostroem}, {Mehta}, {Ravi}, {Martas}, \& {Valenti}}]{Sand2025TNSCR1302....1S}
{Sand}, D., {Pearson}, J., {Knierman}, K., {et~al.} 2025, Transient Name Server Classification Report, 2025-1302, 1

\bibitem[{{Sanders} {et~al.}(2015){Sanders}, {Soderberg}, {Gezari}, {Betancourt}, {Chornock}, {Berger}, {Foley}, {Challis}, {Drout}, {Kirshner}, {Lunnan}, {Marion}, {Margutti}, {McKinnon}, {Milisavljevic}, {Narayan}, {Rest}, {Kankare}, {Mattila}, {Smartt}, {Huber}, {Burgett}, {Draper}, {Hodapp}, {Kaiser}, {Kudritzki}, {Magnier}, {Metcalfe}, {Morgan}, {Price}, {Tonry}, {Wainscoat}, \& {Waters}}]{Sanders2015ApJ...799..208S}
{Sanders}, N.~E., {Soderberg}, A.~M., {Gezari}, S., {et~al.} 2015, \apj, 799, 208

\bibitem[{{Sarin} {et~al.}(2025){Sarin}, {Moriya}, {Singh}, {Gangopadhyay}, {Hinds}, {Schulze}, {Omand}, \& {Das}}]{Sarin2025MNRAS.544.2653S}
{Sarin}, N., {Moriya}, T.~J., {Singh}, A., {et~al.} 2025, \mnras, 544, 2653

\bibitem[{{Schlafly} \& {Finkbeiner}(2011)}]{Schlafly2011ApJ...737..103S}
{Schlafly}, E.~F. \& {Finkbeiner}, D.~P. 2011, \apj, 737, 103

\bibitem[{{Schmutz} {et~al.}(1990){Schmutz}, {Abbott}, {Russell}, {Hamann}, \& {Wessolowski}}]{Schmutz1990ApJ...355..255S}
{Schmutz}, W., {Abbott}, D.~C., {Russell}, R.~S., {Hamann}, W.-R., \& {Wessolowski}, U. 1990, \apj, 355, 255

\bibitem[{{Shrestha} {et~al.}(2024){Shrestha}, {Bostroem}, {Sand}, {Hosseinzadeh}, {Andrews}, {Dong}, {Hoang}, {Janzen}, {Pearson}, {Jencson}, {Lundquist}, {Mehta}, {Ravi}, {Meza Retamal}, {Valenti}, {Brown}, {Jha}, {Macrie}, {Hsu}, {Farah}, {Howell}, {McCully}, {Newsome}, {Padilla Gonzalez}, {Pellegrino}, {Terreran}, {Kwok}, {Smith}, {Schwab}, {Martas}, {Munoz}, {Medina}, {Li}, {Diaz}, {Hiramatsu}, {Tucker}, {Wheeler}, {Wang}, {Zhai}, {Zhang}, {Gangopadhyay}, {Yang}, \& {Guti{\'e}rrez}}]{Shrestha2024ApJ...972L..15S}
{Shrestha}, M., {Bostroem}, K.~A., {Sand}, D.~J., {et~al.} 2024, \apjl, 972, L15

\bibitem[{{Smartt}(2009)}]{Smartt2009ARA&A..47...63S}
{Smartt}, S.~J. 2009, \araa, 47, 63

\bibitem[{{Smartt}(2015)}]{Smartt2015PASA...32...16S}
{Smartt}, S.~J. 2015, \pasa, 32, e016

\bibitem[{{Smartt} {et~al.}(2009){Smartt}, {Eldridge}, {Crockett}, \& {Maund}}]{Smartt2009MNRAS.395.1409S}
{Smartt}, S.~J., {Eldridge}, J.~J., {Crockett}, R.~M., \& {Maund}, J.~R. 2009, \mnras, 395, 1409

\bibitem[{{Smartt} {et~al.}(2004){Smartt}, {Maund}, {Hendry}, {Tout}, {Gilmore}, {Mattila}, \& {Benn}}]{Smartt2004Sci...303..499S}
{Smartt}, S.~J., {Maund}, J.~R., {Hendry}, M.~A., {et~al.} 2004, Science, 303, 499

\bibitem[{{Smith}(2014)}]{Smith2014ARA&A..52..487S}
{Smith}, N. 2014, \araa, 52, 487

\bibitem[{{Smith} {et~al.}(2011){Smith}, {Li}, {Filippenko}, \& {Chornock}}]{Smith2011MNRAS.412.1522S}
{Smith}, N., {Li}, W., {Filippenko}, A.~V., \& {Chornock}, R. 2011, \mnras, 412, 1522

\bibitem[{{Spergel} {et~al.}(2007){Spergel}, {Bean}, {Dor{\'e}}, {Nolta}, {Bennett}, {Dunkley}, {Hinshaw}, {Jarosik}, {Komatsu}, {Page}, {Peiris}, {Verde}, {Halpern}, {Hill}, {Kogut}, {Limon}, {Meyer}, {Odegard}, {Tucker}, {Weiland}, {Wollack}, \& {Wright}}]{Spergel2007ApJS..170..377S}
{Spergel}, D.~N., {Bean}, R., {Dor{\'e}}, O., {et~al.} 2007, \apjs, 170, 377

\bibitem[{{Spiro} {et~al.}(2014){Spiro}, {Pastorello}, {Pumo}, {Zampieri}, {Turatto}, {Smartt}, {Benetti}, {Cappellaro}, {Valenti}, {Agnoletto}, {Altavilla}, {Aoki}, {Brocato}, {Corsini}, {Di Cianno}, {Elias-Rosa}, {Hamuy}, {Enya}, {Fiaschi}, {Folatelli}, {Desidera}, {Harutyunyan}, {Howell}, {Kawka}, {Kobayashi}, {Leibundgut}, {Minezaki}, {Navasardyan}, {Nomoto}, {Mattila}, {Pietrinferni}, {Pignata}, {Raimondo}, {Salvo}, {Schmidt}, {Sollerman}, {Spyromilio}, {Taubenberger}, {Valentini}, {Vennes}, \& {Yoshii}}]{Spiro14}
{Spiro}, S., {Pastorello}, A., {Pumo}, M.~L., {et~al.} 2014, \mnras, 439, 2873

\bibitem[{{Szalai} {et~al.}(2019){Szalai}, {Vink{\'o}}, {K{\"o}nyves-T{\'o}th}, {Nagy}, {Bostroem}, {S{\'a}rneczky}, {Brown}, {Pejcha}, {B{\'o}di}, {Cseh}, {Cs{\"o}rnyei}, {Dencs}, {Hanyecz}, {Ign{\'a}cz}, {Kalup}, {Kriskovics}, {Ordasi}, {P{\'a}l}, {Seli}, {S{\'o}dor}, {Szak{\'a}ts}, {Vida}, {Zsidi}, {Konkoly Team}, {Arcavi}, {Ashall}, {Burke}, {Galbany}, {Hiramatsu}, {Hosseinzadeh}, {Hsiao}, {Howell}, {McCully}, {Moran}, {Rho}, {Sand}, {Shahbandeh}, {Valenti}, {Wang}, {Wheeler}, \& {Supernova Project}}]{Szalai2019ApJ...876...19S}
{Szalai}, T., {Vink{\'o}}, J., {K{\"o}nyves-T{\'o}th}, R., {et~al.} 2019, \apj, 876, 19

\bibitem[{{Tak{\'a}ts} {et~al.}(2014){Tak{\'a}ts}, {Pumo}, {Elias-Rosa}, {Pastorello}, {Pignata}, {Paillas}, {Zampieri}, {Anderson}, {Vink{\'o}}, {Benetti}, {Botticella}, {Bufano}, {Campillay}, {Cartier}, {Ergon}, {Folatelli}, {Foley}, {F{\"o}rster}, {Hamuy}, {Hentunen}, {Kankare}, {Leloudas}, {Morrell}, {Nissinen}, {Phillips}, {Smartt}, {Stritzinger}, {Taubenberger}, {Valenti}, {Van Dyk}, {Haislip}, {LaCluyze}, {Moore}, \& {Reichart}}]{takats_2009N}
{Tak{\'a}ts}, K., {Pumo}, M.~L., {Elias-Rosa}, N., {et~al.} 2014, \mnras, 438, 368

\bibitem[{{Teja} {et~al.}(2023){Teja}, {Singh}, {Sahu}, {Anupama}, {Kumar}, {Nakaoka}, {Kawabata}, {Yamanaka}, {Takey}, \& {Kawabata}}]{Teja2023ApJ...954..155T}
{Teja}, R.~S., {Singh}, A., {Sahu}, D.~K., {et~al.} 2023, \apj, 954, 155

\bibitem[{{Tody}(1986)}]{Tody1986SPIE}
{Tody}, D. 1986, in Society of Photo-Optical Instrumentation Engineers (SPIE) Conference Series, Vol. 627, Instrumentation in astronomy VI, ed. D.~L. {Crawford}, 733

\bibitem[{{Tonry} {et~al.}(2025){Tonry}, {Denneau}, {Weiland}, {Siverd}, {Erasmus}, {Koorts}, {Jordan}, {Suc}, {Smartt}, {Smith}, {Young}, {Nicholl}, {Fulton}, {McCollum}, {Moore}, {Weston}, {Sheng}, {Angus}, {Wilson}, {Aamer}, {Magill}, {Ramsden}, {Shingles}, {Srivastav}, {Gillanders}, {Stevance}, {Cooper}, {Stoppa}, {Tweddle}, {Rhodes}, {Rest}, {Chen}, {Stubbs}, {Sommer}, \& {Schmidt}}]{Tonry2025TNSTR1296....1T}
{Tonry}, J., {Denneau}, L., {Weiland}, H., {et~al.} 2025, Transient Name Server Discovery Report, 2025-1296, 1

\bibitem[{{Tsvetkov} {et~al.}(2006){Tsvetkov}, {Volnova}, {Shulga}, {Korotkiy}, {Elmhamdi}, {Danziger}, \& {Ereshko}}]{Tsvetkov2006A&A...460..769T}
{Tsvetkov}, D.~Y., {Volnova}, A.~A., {Shulga}, A.~P., {et~al.} 2006, \aap, 460, 769

\bibitem[{{Tucker} {et~al.}(2024){Tucker}, {Hinkle}, {Angus}, {Auchettl}, {Hoogendam}, {Shappee}, {Kochanek}, {Ashall}, {de Boer}, {Chambers}, \& et~al.}]{Tucker2024ApJ...976..178T}
{Tucker}, M.~A., {Hinkle}, J., {Angus}, C.~R., {et~al.} 2024, \apj, 976, 178

\bibitem[{{Turatto} {et~al.}(1998){Turatto}, {Mazzali}, {Young}, {Nomoto}, {Iwamoto}, {Benetti}, {Cappellaro}, {Danziger}, {de Mello}, {Phillips}, {Suntzeff}, {Clocchiatti}, {Piemonte}, {Leibundgut}, {Covarrubias}, {Maza}, \& {Sollerman}}]{Turatto1998ApJ...498L.129T}
{Turatto}, M., {Mazzali}, P.~A., {Young}, T.~R., {et~al.} 1998, \apjl, 498, L129

\bibitem[{{Utrobin}(2007)}]{Utrobin2007A&A...461..233U}
{Utrobin}, V.~P. 2007, \aap, 461, 233

\bibitem[{{Valenti} {et~al.}(2016){Valenti}, {Howell}, {Stritzinger}, {Graham}, {Hosseinzadeh}, {Arcavi}, {Bildsten}, {Jerkstrand}, {McCully}, {Pastorello}, {Piro}, {Sand}, {Smartt}, {Terreran}, {Baltay}, {Benetti}, {Brown}, {Filippenko}, {Fraser}, {Rabinowitz}, {Sullivan}, \& {Yuan}}]{Valenti2016MNRAS.459.3939V}
{Valenti}, S., {Howell}, D.~A., {Stritzinger}, M.~D., {et~al.} 2016, \mnras, 459, 3939

\bibitem[{{Whitelock} {et~al.}(1988){Whitelock}, {Catchpole}, {Menzies}, {Feast}, {Winkler}, {Marang}, {Glass}, {Balona}, {Egan}, {Carter}, {Roberts}, {Sekiguchi}, {Laney}, {Lloyd Evans}, {Laing}, {Spencer Jones}, {Fernley}, {James}, {Fairall}, {Monk}, \& {van Wyk}}]{Whitelock1988MNRAS.234P...5W}
{Whitelock}, P.~A., {Catchpole}, R.~M., {Menzies}, J.~W., {et~al.} 1988, \mnras, 234, 5P

\bibitem[{{Yaron} \& {Gal-Yam}(2012)}]{Yaron2012PASP..124..668Y}
{Yaron}, O. \& {Gal-Yam}, A. 2012, \pasp, 124, 668

\bibitem[{{Zapartas} {et~al.}(2019){Zapartas}, {de Mink}, {Justham}, {Smith}, {de Koter}, {Renzo}, {Arcavi}, {Farmer}, {G{\"o}tberg}, \& {Toonen}}]{Zapartas2019A&A...631A...5Z}
{Zapartas}, E., {de Mink}, S.~E., {Justham}, S., {et~al.} 2019, \aap, 631, A5

\bibitem[{{Zapartas} {et~al.}(2021){Zapartas}, {de Mink}, {Justham}, {Smith}, {Renzo}, \& {de Koter}}]{Zapartas2021A&A...645A...6Z}
{Zapartas}, E., {de Mink}, S.~E., {Justham}, S., {et~al.} 2021, \aap, 645, A6

\bibitem[{{Zhang} {et~al.}(2024){Zhang}, {Dessart}, {Wang}, {Zhai}, {Yang}, {Li}, {Lin}, {Valerin}, {Cai}, {Guo}, {Wang}, {Zhao}, {Wang}, \& {Yan}}]{Zhang2024ApJ...970L..18Z}
{Zhang}, J., {Dessart}, L., {Wang}, X., {et~al.} 2024, \apjl, 970, L18

\bibitem[{{Zhang} {et~al.}(2022){Zhang}, {Zhang}, {Danzengluobu}, {Li}, {Zhao}, {Zhang}, {Du}, {Zhu}, \& {Wu}}]{Zhang2022PASP..134g4201Z}
{Zhang}, Y., {Zhang}, T., {Danzengluobu}, {et~al.} 2022, \pasp, 134, 074201

\bibitem[{{Zhao} {et~al.}(2026{\natexlab{a}}){Zhao}, {Benetti}, {Cai}, {Pastorello}, {Elias-Rosa}, {Reguitti}, {Valerin}, {Wang}, {Cappellaro}, {Feng}, {Fiore}, {Fitzpatrick}, {Fraser}, {Isern}, {Kankare}, {Kravtsov}, {Kumar}, {Lundqvist}, {Matilainen}, {Mattila}, {Mazzali}, {Moran}, {Ochner}, {Peng}, {Reynolds}, {Salmaso}, {Srivastav}, {Stritzinger}, {Taubenberger}, {Tomasella}, {Vink{\'o}}, {Wheeler}, {Williams}, {Pei}, {Yang}, {Liu}, {Liu}, \& {Yang}}]{2026A&A...706A.271Z}
{Zhao}, J.-W., {Benetti}, S., {Cai}, Y.-Z., {et~al.} 2026{\natexlab{a}}, \aap, 706, A271

\bibitem[{{Zhao} {et~al.}(2026{\natexlab{b}}){Zhao}, {Pastorello}, {Kumar}, {Cai}, {Dutta}, {Sahu}, {Reguitti}, {Teja}, {Das}, {Moriya}, \& et~al.}]{Zhao2026arXiv260710671Z}
{Zhao}, J.-W., {Pastorello}, A., {Kumar}, B., {et~al.} 2026{\natexlab{b}}, \aap, 715, A126

\bibitem[{{Zhao} {et~al.}(2025){Zhao}, {Hong}, {Sun}, {Niu}, {Maund}, \& {Liu}}]{Zhao2025ApJ...992L..24Z}
{Zhao}, Y.-H., {Hong}, X., {Sun}, N.-C., {et~al.} 2025, \apjl, 992, L24

\end{thebibliography}

\begin{appendix}
\section{Observations and data reductions}
\label{section:data}

\small
\label{sec:app:dataobs}
We carried out multi-band optical follow-up observations of SN~2025gvs after discovery in the Johnson--Cousins \textit{BVRI}, Sloan \textit{ugriz}, and ZTF \textit{gr} bands. The optical data were obtained with the 2.0~m Liverpool Telescope equipped with the IO:O optical imaging camera, 
the 14-inch telescope at Xinglong Observatory with a ZWO camera,
the 0.7~m Thai Robotic Telescope at Sierra Remote Observatories (TRT-SRO), 
and the 70~cm University of Chinese Academy of Sciences Survey Telescope (UCASST).

The raw photometric images were first processed following conventional reduction procedures implemented in \textsc{iraf} \citep{Tody1986SPIE}. The reduction included overscan and bias corrections, trimming, and flat-field normalisation. For observations obtained repeatedly in the same filter during a single night, the individual exposures were median-stacked to improve the signal-to-noise ratio (S/N). The world coordinate system (WCS) of the reduced images was then refined using \textsc{astrometry.net} \citep{Lang2010AJ....139.1782L} and \textsc{scamp} \citep{Bertin2010ascl.soft10063B}.

We carried out the subsequent photometric analysis with the dedicated pipeline \textsc{autophot}\footnote{\textsc{autophot} is a package for transient photometry using PSF fitting and template subtraction, see \url{https://github.com/Astro-Sean/autophot}} \citep{Brennan2022A&A...667A..62B}. The pipeline incorporates several established photometric tools, including \textsc{photutils} \citep{Photoutils_Bradley202514889440} for source detection and flux estimation and \textsc{hotpants} \citep{Becker2015ascl} for image subtraction. Since SN~2025gvs lies against a region affected by host-galaxy emission, template subtraction was adopted to minimise the contribution from the underlying galaxy. The SN photometry was extracted through point spread function (PSF) fitting, with the PSF determined from isolated, unsaturated field stars. The derived PSF model was subsequently removed from the science images, and the residual flux at the SN position was inspected to assess the quality of the fit. For epochs at which the SN was not significantly detected, limiting magnitudes were estimated instead.
The instrumental photometry was transformed to the corresponding standard photometric systems by deriving instrumental zero points (ZPs) and colour terms (CTs). For the majority of the filters, these calibration quantities were determined through synthetic photometry based on Gaia XP spectra using the \textsc{gaiaxpy}\footnote{\textsc{gaiaxpy} is a package to facilitate handling Gaia BP/RP spectra as distributed from the Gaia archive, see \url{https://gaia-dpci.github.io/GaiaXPy-website/}} \citep{GAIAXPY_Daniela202517943031} package. We further applied corrections based on a local sequence of standard stars surrounding the SN to account for variations in the photometric zero point during non-photometric conditions and to improve the consistency and accuracy of the final photometry.
Additionally, we incorporated archival photometric observations from several publicly available surveys, including ATLAS, ASAS-SN, and ZTF. 

The spectroscopic data were obtained using the following telescopes and instruments: the 2.3~m Bok Telescope equipped with the Boller \& Chivens spectrograph (B\&C), the 2.0~m Liverpool Telescope equipped with the Spectrograph for the Rapid Acquisition of Transients (SPRAT), and the 2.16~m telescope at Xinglong Observatory equipped with the Beijing Faint Object Spectrograph and Camera (BFOSC).

The spectroscopic observations of SN~2025gvs were reduced with standard procedures implemented in the \textsc{iraf} package. The raw two-dimensional frames were first corrected for instrumental effects through bias and overscan subtraction, trimming, and flat-field correction, following the general reduction scheme adopted for the photometric observations. One-dimensional spectra were subsequently extracted from the calibrated two-dimensional images using optimal extraction techniques. The wavelength scale was established from arc-lamp exposures acquired during the corresponding observing nights, and the relative flux response was calibrated using spectrophotometric standard stars.
The reliability of the flux calibration was assessed by comparing the resulting spectra with photometric measurements obtained at similar epochs, with appropriate scaling applied where necessary. Telluric absorption was then corrected using observations of spectrophotometric standard stars. The complete spectroscopic observing log is provided in Table~\ref{tab:spec}.

\section{Acknowledgements}
\scriptsize

We acknowledge the support of the staffs of the various observatories at which data were obtained.
We thank Yinan Zhu of Xinglong Observatory for assistance with the acquisition of photometric data of SN~2025gvs.

This work is funded by the Strategic Priority Research Program of the ChineseAcademy of Sciences grants No. XDB0550102 (part of No. XDB0550100) and No. XDB0550303 (part of No. XDB0550300).
This work is partly supported by the National Key Research and Development Program of China (No.~2023YFC2206704), and the Fundamental Research Funds for the Central Universities.
This project has received funding from the European Research Council (ERC) under the Horizon Europe research and innovation programme of the European Union (grant agreement No.~101221278, project OUTLIERS).
This work is part of grant CEX2025-001609-S, awarded to the Instituto de Astrof\'isica de Canarias under the Severo Ochoa Centre of Excellence programme and funded by MICIU/AEI/10.13039/501100011033.

D.A. also acknowledges financial support from the Spanish Ministry of Science and Innovation (MICINN) under the 2021 Ram\'on y Cajal programme (MICINN RYC2021-032609).
Z.G. is supported by the FONDECYT Iniciaci\'on project 11260176. This work is also supported by the China--Chile Joint Research Fund (CCJRF No.~2301) and the Chinese Academy of Sciences South America Center for Astronomy (CASSACA) Key Research Project E52H540301.
BK acknowledges support from the ``Special Project for High-End Foreign Experts", Xingdian Funding from Yunnan Province, China and the National Key Research and Development Program of China (Grant No. 2024YFA1611603).   
WXL is supported by the NSFC (Grant Nos. 12120101003 and 12373010), the National Key R\&D Program of China (Grant Nos. 2022YFA1602902 and 2023YFA1607804), the Strategic Priority Research Program of the Chinese Academy of Sciences (Grant Nos. XDB0550100 and XDB0550000), and the NAOC Programs (Grant Nos. E5ZB7801).
FP acknowledges support from the MICINN under grant numbers PID2022-141915NB-C21 and PID2022-137779OB-C44.

We acknowledge ESA Gaia, DPAC and the Photometric Science Alerts Team (\url{http://gsaweb.ast.cam.ac.uk/alerts}).
This work has made use of data from the Asteroid Terrestrial-impact Last Alert System (ATLAS) project. ATLAS is primarily funded to search for near-Earth objects through NASA grants NN12AR55G, 80NSSC18K0284, and 80NSSC18K1575; byproducts of the NEO search include images and catalogs from the survey area. The ATLAS science products have been made possible through the contributions of the University of Hawaii Institute for Astronomy, the Queen's University Belfast, STScI, and the South African Astronomical Observatory, and The Millennium Institute of Astrophysics (MAS), Chile.
We thank Las Cumbres Observatory and its staff for their continued support of ASAS-SN. ASAS-SN is funded in part by the Gordon and Betty Moore Foundation through grants GBMF5490 and GBMF10501 to the Ohio State University, and also funded in part by the Alfred P. Sloan Foundation grant G-2021-14192. Development of ASAS-SN has been supported by NSF grant AST-0908816, the Mt. Cuba Astronomical Foundation, the Center for Cosmology and AstroParticle Physics at the Ohio State University, the Chinese Academy of Sciences South America Center for Astronomy (CAS-SACA), and the Villum Foundation.
This research has made use of the NASA/IPAC Extragalactic Database (NED), which is operated by the Jet Propulsion Laboratory, California Institute of Technology, under contract with the National Aeronautics and Space Administration.
{\sc iraf} was distributed by the National Optical Astronomy Observatory, which was managed by the Association of Universities for Research in Astronomy (AURA), Inc., under a cooperative agreement with the U.S. NSF.
This work made use of observations and services provided by XUANJI (Xinglong Universal Automatic Network for Joint transient Investigation), a distributed telescope network for high-cadence surveys of nearby galaxies and rapid follow-up of survey-detected transients. We acknowledge the XUANJI team and the participating observatories for the development.
The authors used OpenAI’s ChatGPT to assist with language editing. The authors reviewed and verified the AI-assisted content and take full responsibility for the final manuscript.

\normalsize

\section{Supporting Material}
\label{appendix:SpecInfo}

\begin{table*}[!htbp]
\centering
\caption{Parameters for the comparison sample of SNe II.}
\label{tab:SNe_II}
\resizebox{\textwidth}{!}{
\begin{tabular}{cccccccc}
\hline\hline
SN II & Explosion Date & Redshift & Distance & $E(B-V)$&  $M^{peak}_{R}$&$L_{peak}$ &  References \\
    & [MJD] & $z$ & [Mpc] & [mag] & [mag] &[erg s$^{-1}$] &\\
\hline

1987A    &  46849.8  &0.00096 & $0.05$  &0.15 & $-16.59 \pm 0.04  $ &  $4.08\times 10 ^{41}$     & 1\\
1999em    &  51474.3  &0.002392 & $11.50$  &0.10& $\sim -17.00$ &1.23 $\times 10 ^{42}$     & 2\\
2000cb    &  51657.0  &0.0064 & $32.39$  &0.114& $-16.72 \pm 0.10 $ &  $3.62\times 10 ^{41}$     & 3\\
2005cs &  53548.5 $\pm$ 0.5   &0.0015 & $7.11 \pm 1.08$  & 0.05& $-15.29 \pm 0.05 $ &  $2.06\times 10 ^{41}$     & 4\\
2012aw&  56002.1    &0.003 & $9.90 \pm 0.10$  & 0.074 & $-17.06 \pm 0.03 $ &  $2.36\times 10 ^{42}$     & 5\\
2017eaw   &  57886.0  $\pm$ 1.0  & 0.00013& 6.85 $\pm$ 0.63  &0.41  &  $-17.87 \pm$ 0.02 &$1.91\times 10 ^{42}$  &6\\
2018gj&  58127.3 $\pm$ 1.4   &0.00454 & $19.61\pm1.37$  & 0.08$\pm$0.02& $\sim -17.30 $ &  $3.18\times10^{42}$     & 7\\
2024ggi &$60410.8\pm 0.3$&0.002215&$7.20 \pm 0.20$& 0.154 &$-18.08 \pm$ 0.14&$2.09\times 10 ^{42}$&8\\
\hline
2025gvs &$60770.0 \pm 0.5$ &  0.00907$\pm$0.00008  &  37.50$\pm$ 0.33  &$0.050 \pm 0.005$  & $-17.59 \pm$ 0.03&  $1.11\times 10 ^{42}$   &9\\
\hline

\end{tabular}
}
\raggedright
\footnotesize
1 = \cite{Catchpole1988MNRAS.231P..75C,Catchpole1989MNRAS.237P..55C,Whitelock1988MNRAS.234P...5W} , 2 = \cite{Leonard2002AAS...201.2303L, Elmhamdi2002PhotometryAS, Utrobin2007A&A...461..233U}, 3 =\cite{Kleiser2011MNRAS.415..372K}  ,4= \cite{Tsvetkov2006A&A...460..769T, Pastorello2009MNRAS.394.2266P} , 5= \cite{Bose2013MNRAS.433.1871B}, 6 = \cite{Buta2019MNRAS.487..832B, Szalai2019ApJ...876...19S}, 7=\cite{Teja2023ApJ...954..155T, Niu2026arXiv260106577N}, 8 = \cite{Jacobson2024ApJ...972..177J,  Shrestha2024ApJ...972L..15S, Zhang2024ApJ...970L..18Z, Ertini2025A&A...699A..60E}, 9 =  This work.
\end{table*}
\begin{table*}[!htbp]
\caption{Log of spectroscopic observations of SN~2025gvs.}
\label{tab:spec}
\centering
\resizebox{\textwidth}{!}{
\begin{tabular}{cccccccc}
\hline
\hline
Epoch & MJD & Phase$^a$ & Telescope+Instrument & Grism/Grating+Slit & Spectral range & Resolution & Exp. time \\
 & & [days] & & & [\AA] & [\AA] & [s] \\
\hline
2025-04-06 & 60771.46 & +1.46 & Bok+B\&C$^b$ & $-$ & $4000-7970$ & $-$ & $900$ \\
2025-04-07 & 60772.19 & +2.19 & LT+SPRAT & Wasatch600, blue + $1.8"$ & $4000-8000$ & 18 & 1800 \\
2025-04-07 & 60772.43 & +2.43 & XL2.16~m+BFOSC & gm4 & $3500-8500$ & 14 & 3000   \\
2025-04-08 & 60773.06 & +3.06 & LT+SPRAT & Wasatch600, blue + $1.8"$ & $4000-8000$ & 18 & $2\times900$ \\
2025-04-08 & 60773.45 & +3.45 & XL2.16~m+BFOSC & gm4 & $3500-8500$ & 14 & $2\times1800$   \\
2025-04-13 & 60778.44 & +8.44 & XL2.16~m+BFOSC & gm4 & $3500-8500$ & 14 & $1800$   \\
2025-04-21 & 60786.43 & +16.43 & XL2.16~m+BFOSC & gm4 & $3500-8500$ & 14 & $1800$   \\
2025-04-25 & 60790.03 & +20.03 & LT+SPRAT & Wasatch600, blue + $1.8"$ & $4000-8000$ & 18 & $900$ \\
2025-04-28 & 60793.09 & +23.09 & LT+SPRAT & Wasatch600, blue + $1.8"$ & $4000-8000$ & 18 & $900$ \\
2025-05-02 & 60797.03 & +27.03 & LT+SPRAT & Wasatch600, blue + $1.8"$ & $4000-8000$ & 18 & $900$ \\
2025-05-02 & 60797.44 & +27.44 & XL2.16~m+BFOSC & gm4 & $3500-8500$ & 14 & $2\times1800$   \\
2025-05-05 & 60800.05 & +30.05 & LT+SPRAT & Wasatch600, blue + $1.8"$ & $4000-8000$ & 18 & $900$ \\
2025-05-15 & 60810.06 & +40.06 & LT+SPRAT & Wasatch600, blue + $1.8"$ & $4000-8000$ & 18 & $900$ \\
2025-05-25 & 60820.09 & +50.09 & LT+SPRAT & Wasatch600, blue + $1.8"$ & $4000-8000$ & 18 & $900$ \\
2025-06-02 & 60828.46 & +58.46 & XL2.16~m+BFOSC & gm4 & $3500-8500$ & 14 & $2\times1800$   \\
2025-06-03 & 60829.47 & +59.47 & XL2.16~m+BFOSC & gm4 & $3500-8500$ & 14 & $2\times1800$   \\
2025-06-05 & 60831.03 & +61.03 & LT+SPRAT & Wasatch600, blue + $1.8"$ & $4000-8000$ & 18 & $900$ \\
2025-06-07 & 60833.30 & +63.30 & XL2.16~m+BFOSC & gm4 & $3500-8500$ & 14 & $2\times1800$   \\
2025-07-06 & 60862.94 & +92.94 & LT+SPRAT & Wasatch600, red + $1.8"$ & $4000-8000$ & 18 & $900$ \\
2025-08-01 & 60888.96 & +118.96 & LT+SPRAT & Wasatch600, red + $1.8"$ & $4000-8000$ & 18 & $900$ \\
2025-08-08 & 60895.94 & +125.94 & LT+SPRAT & Wasatch600, red + $1.8"$ & $4000-8000$ & 18 & $900$ \\
2025-08-12 & 60899.90 & +129.90 & LT+SPRAT & Wasatch600, red + $1.8"$ & $4000-8000$ & 18 & $900$ \\
2025-09-12 & 60930.87 & +160.87 & LT+SPRAT & Wasatch600, red + $1.8"$ & $4000-8000$ & 18 & $2\times900$ \\
2025-10-04 & 60952.84 & +182.84 & LT+SPRAT & Wasatch600, red + $1.8"$ & $4000-8000$ & 18 & $2\times900$ \\
\hline
\multicolumn{8}{l}{%
\parbox{\textwidth}{%
$^a$ Phases are calculated relative to the explosion epoch (MJD = 60770.0) in the observer frame.\\
$^b$ The spectrum was obtained from the Transient Name Server \cite[\url{https://www.wis-tns.org/object/2025gvs};][]{Sand2025TNSCR1302....1S}; instrumental details are unavailable.
}
}\\
\end{tabular}}
\end{table*}
\begin{table}
\caption{Best-fitting core parameters and corresponding $2\sigma$ uncertainties from the bolometric light-curve modelling of SN~2025gvs.}
\label{tab:LC3}
\centering
  \begin{tabular}{ccc}
  \hline\hline
Parameter & Best-fit value & Prior range\\
  \hline
Initial radius [$R_0$ ($10^{13}$ cm)] & $2.86^{+0.68}_{-1.73}$ & 1--4 \\
Ejecta mass [$M_\mathrm{ej}$ (M$_\odot$)] & $7.60^{+0.37}_{ -1.00}$ & 5--20\\
Kinetic energy [$E_{\rm k}$ (10$^{51}$ ergs)] & $2.39^{+0.56}_{-0.26}$ & 1--5 \\
Thermal energy [$E_\mathrm{th}$ (10$^{51}$ ergs)] & $0.79^{+0.64}_{-0.18}$ & 0.01--2\\
Ni mass [${}^{56}$Ni (M$_\odot$)]& $0.0432$  &  -  \\
\hline
\end{tabular}
\end{table}
\begin{table}
\centering
\caption{Best-fitting parameters and prior ranges for the Type~II surrogate model applied to SN~2025gvs.}
\begin{tabular}{ccc}
\hline\hline
Parameter & Best-fit value & Prior range\\
\hline
        $M_{\rm ZAMS}$ [$M_{\odot}$] & $10.90^{+0.05}_{ -0.04}$  & 10 - 18 \\
        ${}^{56}$Ni [$M_{\odot}$]& $0.040^{+0.001}_{ -0.001}$  & 0.001 - 0.3 \\
        $\log_{10}\dot{M}[M_{\odot}\,\mathrm{yr}^{-1}]$& $-4.97^{+0.04}_{ -0.02}$ & $-5$ - $-3$ \\
        $\beta$ &$4.84^{+0.10}_{ -0.14}$  & 0.5 - 5 \\
        $R_{\rm csm}$ [$10^{14}$cm]& $5.70^{+0.35}_{ -0.31}$ & 1 - 10 \\
        $E_{\rm sn}$ [$10^{51}$erg]& $1.86^{+0.02}_{ -0.02}$ & 0.5 - 5 \\
        \hline
    \end{tabular}
    \label{tab:redback}
\end{table}

\end{appendix}

\end{document}